\documentclass[a4paper,fleqn,usenatbib]{mnras}

\usepackage[T1]{fontenc}
\usepackage{ae,aecompl}

\usepackage{graphicx}
\usepackage{subcaption}
\usepackage{caption}
\usepackage{amsmath,amssymb,bm}	
\usepackage{newtxtext,newtxmath}

\usepackage{placeins} % allows \FloatBarrier
\usepackage{xcolor}
\usepackage{orcidlink}

\title[JEWELS]{JWST weak-lensing analysis pipeline (JEWELS) and its application to seven galaxy clusters imaged for the PEARLS and UNCOVER surveys}

\author[M. Golubchik et al.]{
Miriam Golubchik\orcidlink{0000-0001-9411-3484},$^{1}$\thanks{E-mail: golubmir@post.bgu.ac.il}
Ron Peled,$^{1}$
Adi Zitrin\orcidlink{0000-0002-0350-4488},$^{1}$\thanks{E-mail: zitrin@bgu.ac.il}
Rogier A. Windhorst\orcidlink{0000-0001-8156-6281},$^{2}$
Rafael Ortiz~III\orcidlink{0000-0002-6150-833X},$^{2}$
\newauthor
Anton M. Koekemoer\orcidlink{0000-0002-6610-2048},$^{3}$
Jose M. Diego\orcidlink{0000-0001-9065-3926},$^{8}$
Tom J. Broadhurst\orcidlink{0000-0002-8785-8979},$^{4,5,6}$
Lukas J. Furtak\orcidlink{0000-0001-6278-032X},$^{9,10}$
\newauthor
Joseph F. V. Allingham\orcidlink{0000-0003-2718-8640},$^{1}$
Gibson B. Bowling\orcidlink{0009-0007-0782-0721},$^{2}$
Christopher J. Conselice\orcidlink{0000-0003-1949-7638},$^{7}$
Norman A. Grogin\orcidlink{0000-0001-9440-8872},$^{3}$
\newauthor
Richard Pan\orcidlink{0000-0002-9651-5716}$^{11}$
and Massimo Ricotti\orcidlink{0000-0003-4223-7324}$^{12}$
\smallskip
\\
$^{1}$Department of Physics, Ben-Gurion University of the Negev, P.O. Box 653, Be'er-Sheva 84105, Israel\\
$^{2}$School of Earth and Space Exploration, Arizona State University, Tempe, AZ 85287-6004, USA\\
$^{3}$Space Telescope Science Institute, 3700 San Martin Drive, Baltimore, MD 21218, USA\\
$^{4}$Department of Theoretical Physics, University of Basque Country UPV/EHU, Bilbao, Spain\\
$^{5}$Ikerbasque, Basque Foundation for Science, Bilbao, Spain\\ 
$^{6}$Donostia International Physics Center, Paseo Manuel de Lardizabal, 4, San Sebastian, 20018, Spain\\
$^{7}$Jodrell Bank Centre for Astrophysics, Alan Turing Building, University of Manchester, Oxford Road, Manchester M13 9PL, UK\\
$^{8}$Instituto de F\'isica de Cantabria (IFCA), Avda. Los Castros s/n, 39005 Santander, Spain\\
$^{9}$Cosmic Frontier Center, The University of Texas at Austin, Austin, TX 78712, USA\\
$^{10}$Department of Astronomy, The University of Texas at Austin, Austin, TX 78712, USA\\
$^{11}$Department of Physics and Astronomy, Tufts University, 574 Boston Ave., Medford, MA 02155, USA\\
$^{12}$Department of Astronomy, University of Maryland, College Park, MD 20742, USA
}

\date{Accepted XXX. Received YYY; in original form ZZZ}
\pubyear{2026}

\begin{document}

\label{firstpage}
\pagerange{\pageref{firstpage}--\pageref{lastpage}}

\maketitle

\begin{abstract}
JWST provides unprecedented weak lensing (WL) capability 
for studying galaxy clusters. Here we present an optimised pipeline that inverts JWST image distortions into a model-independent map of the projected matter distribution using the \cite{KaiserSquires_1993} technique. The pipeline is particularly well suited to JWST imaging, whose high angular resolution enables more accurate shape measurements, while its depth allows a larger population of faint background sources to be used for the analysis, enhancing the WL signal. As a proof-of-concept we tested our pipeline on the well-studied Abell 2744 galaxy cluster in UNCOVER data and then applied it to six other clusters imaged with NIRCam as part of the PEARLS survey: MACS J0416.1$-$2403, MACS J1149.5+2223, \emph{El Gordo}, RM J121218.5+273255.1, PLCK G165.7+67.0, and CLIO. The resultant mass maps broadly follow the light distribution of the clusters, as well as previous lensing analyses where they exist, showing that the signal is well recovered --- a conclusion also verified by running the pipeline on simulated data. The pipeline is made publicly available and can be easily used for future studies of galaxy clusters with JWST or in wide sky surveys such as those anticipated from the \textit{Nancy Grace Roman} Space Telescope. 
\end{abstract}


% \keywords{dark matter}

\section{Introduction} 
\label{sec:Introduction}

Weak gravitational lensing (WL) is one of the most powerful probes of the projected matter distribution in the Universe \citep{Refregier2003}. Unlike dynamical or baryonic tracers, WL does not require assumptions regarding the physical state, equilibrium, or composition of the underlying matter distribution, making it particularly valuable for studying complex and dynamically active systems such as galaxy clusters \citep[e.g.,][]{Bartelmann_Schneider_2001, Hoekstra_Jain_2008, Gruen2014, Umetsu_2020}.

In the WL regime, gravitational deflections induce only small distortions in the observed shapes of background galaxies. Because the intrinsic shapes and orientations of galaxies are not known a priori, the lensing signal cannot be detected from individual sources and instead emerges statistically through coherent alignments of large populations of background galaxies. The first observational evidence for such systematic alignments around galaxy clusters was reported by \cite{Tyson_1990} in Abell 1689, demonstrating the potential of WL as a probe of the dark matter distribution beyond the strong-lensing cluster core. \citet{KaiserSquires_1993} then showed how the projected mass distribution can be reconstructed from the measured shear, a method later extended to finite data fields \citep{Seitz_Schneider1996}.

Reliable WL measurements require deep observations, high source densities, accurate galaxy-shape measurements, and robust control of instrumental effects such as the PSF \citep[e.g.][]{KSB_1995,Kilbinger2015,Mandelbaum2018}. In addition, foreground and cluster-member galaxies must be separated from the background source population, commonly through photometric-redshift or colour-selection techniques \citep[e.g.][]{Medezinski2010,Umetsu2014}. Since the shear is measured statistically, by averaging the shapes of many galaxies, the reconstruction faces a trade-off between spatial resolution and noise: finer sampling leaves fewer galaxies in each resolution element to estimate the local shear.
The Hubble Space Telescope (HST) revolutionised gravitational-lensing studies through its high-resolution imaging capabilities, enabling both detailed strong-lensing analyses \citep[e.g.][]{Broadhurst2005,Zitrin_2009,Jauzac2015A2744,Golubchik2022} and increasingly precise WL measurements \citep[e.g.][]{Smith2005MNRAS.359..417S,Jee2005,Clowe2006,Heymans2008,Zitrin_2015,Schrabback2018,Finner2023}. The James Webb Space Telescope (JWST), launched in 2021, extends these capabilities substantially through its larger collecting area, deeper infrared sensitivity, and improved angular resolution. These properties enable the detection and morphological characterisation of significantly fainter galaxies, thereby increasing the effective background-source density available for WL analyses. Although JWST has a relatively small field of view (FOV) compared to wide-field ground-based instruments, its depth and image quality make it particularly well suited for detailed WL studies around cluster cores and intermediate-scale substructures \citep[e.g.][]{Finner2023SMACS0723, Harvey_2024, Cha2025Bullet}.

In this work, we present the \textbf{J}ames W\textbf{E}bb Space Telescope \textbf{WE}ak-\textbf{L}en\textbf{S}ing analysis pipeline (JEWELS), a non-parametric WL pipeline designed originally for JWST/NIRCam imaging, that can also be easily applied to other instruments, such as the Wide Field Instrument of the recently launched \textit{Nancy Grace Roman Space Telescope} \citep[see for example][for a first cluster WL analysis with Roman]{Finner2026}. The pipeline measures galaxy ellipticities through PSF-convolved Sérsic-profile fitting, reconstructs the shear field by spatially averaging source ellipticities, and infers the projected mass distribution through the Kaiser \& Squires inversion formalism \citep{KaiserSquires_1993}.

As a proof of concept, we first apply the pipeline to Abell 2744 \citep[A2744; Pandora's Cluster;][]{Abell_1989}, one of the best studied lensing clusters to date. Located at $z = 0.308$, A2744 has been extensively investigated using both strong- and WL techniques \citep[e.g.][]{Merten_2011, Medezinski_2016, Jauzac_2016, Richard_2021, Bergamini_2023}. The cluster was observed to substantial depth ($\sim$29 AB) as part of the Hubble Frontier Fields programme \citep{Lotz_2017}, leading to numerous strong-lensing studies and discoveries of highly magnified high-redshift galaxies \citep[e.g.][]{Zheng2014ApJ...795...93Z,Zitrin_2014, Atek_2014, Mahler_2017}. Early observations with JWST such as those from the UNCOVER programme \citep{Bezanson2024,Weaver_2024} or GLASS \citep[see][]{Roberts_Borsani_2023}, identified new high-redshift objects \citep[e.g.][]{Furtak_2023,Greene2024ApJ...964...39G,Castellano2024ApJ...972..143C,Wang2023ApJ...957L..34W}, as well as additional strong-lensing constraints and improved mass models of the cluster core \citep{Furtak_Zitrin_2023,Bergamini_2023}. In addition,
\citet{Harvey_2024} performed a JWST WL analysis of
A2744 using a dedicated shear-measurement framework, and \citet{Cha_2024} performed a non-parametric strong+weak lensing analysis of the cluster in JWST data. Most recently, \citet{Cha2026A2744WL} presented an additional analysis of the cluster, revealing its large-scale filaments from WL signatures (these three later works were published during the analysis or writing of this work). A2744, therefore, provides an ideal benchmark for validating our WL reconstruction pipeline. Here we use the UNCOVER programme's data \citep{Bezanson2024,Weaver_2024} for A2744. 

After validating the pipeline on A2744, we apply it to six additional galaxy clusters imaged with JWST for the PEARLS programme \citep{Windhorst2023PEARLS}: MACS J0416.1$-$2403 (MACS0416), MACS J1149.5+2223 (MACS1149), ACT-CL J0102$-$4915 (\emph{El Gordo}), RM J121218.5+273255.1 (RMJ1212), PLCK G165.7+67.0 (G165), and CLIO.

MACS0416 ($z=0.396$) and MACS1149 ($z=0.544$) are massive X-ray selected clusters from the MAssive Cluster Survey \citep[MACS;][]{Ebeling2001, Ebeling2007, Mann2012} 
and two of the six Hubble Frontier Fields \citep{Lotz_2017}, and as such among the best studied lensing clusters. MACS0416 is an elongated, merging system with two main mass components, whose strong-lensing models are constrained by a very large number of multiple images \citep[e.g.][]{Zitrin2013M0416, Jauzac2014M0416, Bergamini2023M0416, Diego2024M0416} and whose mass distribution was also mapped with WL \citep[e.g.][]{Jauzac2015M0416, Umetsu2016CLASH,Gonzalez2020M0416}.

MACS1149 is a prominent cluster lens \citep{Zitrin_Broadhurst_2009,Smith2009M1149}, hosting the first multiply imaged supernova, SN Refsdal \citep{Kelly2015Refsdal}, and the first caustic-crossing event of a distant star \citep{Kelly2018}. Lens models of the cluster predicted the reappearance of the supernova in another image of its host galaxy \citep[e.g.][]{Oguri2015Refsdal, Sharon2015Refsdal, Diego2016Refsdal, Jauzac2016Refsdal, Kawamata2016HFF, Grillo2016Refsdal, Treu2016Refsdal}. The measured time delays of the supernova images \citep{Kelly2023RefsdalDelays} allowed for a measurement of the Hubble constant \citep{Kelly2023RefsdalH0}; see also \citet{Grillo2018Refsdal, Grillo2024Refsdal}. The cluster has been modelled extensively with strong lensing \citep[e.g.][]{Rau2014M1149, Zitrin2021M1149, Schuldt2024M1149}, most recently with JWST data \citep{Allingham2026VENUS}, and with combined strong-lensing and WL analyses \citep[e.g.][]{Zitrin_2015, Umetsu2016CLASH, Finney2018M1149}.

\emph{El Gordo} ($z=0.87$) was first identified by the Atacama Cosmology Telescope through its Sunyaev--Zel'dovich signal \citep{Menanteau2012}. It ranks among the most massive clusters known beyond $z\sim0.6$ and is a major merger of two subclusters \citep{Menanteau2012}. Its first strong-lensing model was constructed by \citet{Zitrin2013ElGordo}, and was followed by further strong-lensing analyses with HST data from the RELICS programme \citep{Cerny2018RELICS, Diego2020ElGordo} and with VLT/MUSE spectroscopy \citep{Caminha2023ElGordo}. HST WL analyses mapped the two subclusters and found them to differ in mass by a factor of only $\sim$1.5--2 \citep{Jee2014ElGordo, Kim2021ElGordo}. More recently, the cluster was modelled with JWST imaging from PEARLS \citep{Diego2023ElGordo, Frye2023ElGordo}.

RM J121218.5+273255.1 \citep[RMJ1212, also known as A1489;][]{Rykoff_2014, Abell_1958} is a massive cluster at $z=0.35$. Multiple images identified in HST imaging were used to build its strong-lensing model, which yields an Einstein radius of about $32''$ for sources at $z_s=2$ \citep{Zitrin_2020}. Redshifts of nearly 200 cluster members give a dynamical mass of $M_{200}\simeq1.3\times10^{15}\,M_\odot$, and the large velocity differences between its brightest galaxies suggest that the cluster has not yet relaxed \citep{Rines_2022}.

G165 ($z=0.35$) was identified as a lens through the bright dusty star-forming galaxy it magnifies, selected with \textit{Planck} and \textit{Herschel} \citep{Canameras_2015, Frye_2019}. Its strong-lensing analysis shows a bimodal mass distribution \citep{Frye_2019}, and photometric and spectroscopic data suggest that the two components may be merging \citep{Pascale_2022}. The PEARLS imaging of G165 led to the discovery of SN H0pe, a Type Ia supernova lensed into three images \citep{Frye_2024}. The time delays between its images \citep{Pierel2024H0pe, Chen2024H0pe}, combined with several independent strong-lensing models, provided a measurement of $H_0$ \citep{Pascale2025, Grayling2026H0pe}, and since the intrinsic brightness of the supernova is known, it also allows the magnifications predicted by these models to be tested directly \citep{Agrawal2026H0pe}.

CLIO ($z=0.42$) was identified from spectroscopic redshifts in the GAMA survey. \citet{Griffiths_2018} estimated its mass dynamically, from the velocity dispersion of its member galaxies, and constructed preliminary strong-lensing models, since no multiple-image systems could be confirmed; they noted that WL measurements are needed to constrain its mass distribution beyond the core.
To our knowledge, none of the last three clusters has a published WL reconstruction.

For the shape measurements in this work, we use JWST/NIRCam F200W imaging for all seven clusters. F200W balances a high density of detected background galaxies with a sharp PSF (FWHM $\simeq 0.064''$, about 1.6 pixels of $0.04''$; the native pixel of the F200W detectors is $0.031''$), which makes the PSF correction of small, faint galaxies more robust than in the longer-wavelength filters.

The structure of this paper is as follows. Section~\ref{sec:Theoretical foundations} summarises the WL formalism relevant to this work. Section~\ref{sec:data} describes the observational datasets and source-selection procedure. Section~\ref{sec:shape_pipeline} presents the methodology used to recover intrinsic galaxy shapes and correct for PSF effects. Section~\ref{sec:reconstruction} describes the reconstruction of the shear field and the convergence, an end-to-end test with simulated data, uncertainty estimation, resolution optimisation, and mass-estimation procedures. The resulting WL reconstructions for the seven galaxy clusters are presented in Section~\ref{sec:Results}. Section~\ref{sec:Discussion} discusses the performance of the reconstruction pipeline and the relation between the reconstructed mass and light distributions. Finally, our conclusions are summarised in Section~\ref{sec:Summary and conclusions}.

Throughout this work we assume a flat $\Lambda$CDM cosmology with
$H_0 = 70 \,\mathrm{km\,s^{-1}\,Mpc^{-1}}$,
$\Omega_{\Lambda}=0.7$,
and $\Omega_{\mathrm{m}}=0.3$.

\section{WL Formalism}
\label{sec:Theoretical foundations}

\subsection{Convergence and shear}

In the thin-lens approximation, the mapping between the source position ${\beta}$ and image position ${\theta}$ is given by
\begin{equation}
{\beta}
=
{\theta}
-
{\alpha}({\theta}),
\end{equation}
where ${\alpha}$ is the reduced deflection angle. The local lens mapping between the source-plane and the image-plane is characterised by the Jacobian matrix
\begin{equation}
A_{ij}
=
\frac{\partial \beta_i}{\partial \theta_j}
=
\delta_{ij}
-
\Psi_{ij},
\end{equation}
where $\Psi$ is the lensing potential. Writing the Jacobian in terms of the convergence $\kappa$ and shear components $(\gamma_1,\gamma_2)$ yields
\begin{equation}
A
=
\begin{pmatrix}
1-\kappa-\gamma_1 & -\gamma_2 \\
-\gamma_2 & 1-\kappa+\gamma_1
\end{pmatrix}.
\end{equation}
The convergence is related to the projected surface mass density $\Sigma$ through
\begin{equation}
\kappa
=
\frac{\Sigma}{\Sigma_c},
\end{equation}
where $\Sigma_c$ is the critical surface density for lensing. In the WL regime, nominally, $\kappa \ll 1$ and $|\gamma| \ll 1$, such that background galaxies are only weakly distorted and remain singly imaged.
The convergence produces isotropic magnification, whereas the shear components generate anisotropic distortions in the observed galaxy shapes. The shear behaves as a spin-2 quantity under coordinate rotations and is commonly expressed through the complex quantity
\begin{equation}
\gamma
=
\gamma_1 + i\gamma_2.
\end{equation}
\subsection{Kaiser--Squires inversion}
\label{subsec:KS inversion technique}
Following \citet{KaiserSquires_1993}, the convergence field may be reconstructed from the measured shear through Fourier-space inversion. The convergence and shear, $\kappa$, $\gamma_1$ and $\gamma_2$, are combinations of the second derivatives of the lensing potential, $\Psi_{ij}$, each can be written as a sum of plane waves, $\hat{f}(\mathbf{k})=\int f(\boldsymbol{\theta})\,e^{i\mathbf{k}\cdot\boldsymbol{\theta}}\,d^2\theta$, where $\boldsymbol{\theta}=(\theta_1,\theta_2)$ is the angular position on the sky and $\mathbf{k}=(k_1,k_2)$ is the corresponding wave vector. In Fourier space, the partial derivative $\partial/\partial\theta_j$ becomes a multiplication by $-ik_j$, so the second derivatives $\partial^2/\partial\theta_i\partial\theta_j$ become $-k_ik_j$, and the relations between the lensing potential, convergence, and shear become algebraic:
\begin{equation}
\hat{\kappa}(\mathbf{k})
=
-
\frac{1}{2}
k^2
\hat{\Psi}(\mathbf{k}),
\end{equation}
\begin{equation}
\hat{\gamma}_1(\mathbf{k})
=
-
\frac{1}{2}
(k_1^2-k_2^2)
\hat{\Psi}(\mathbf{k}),
\end{equation}
and
\begin{equation}
\hat{\gamma}_2(\mathbf{k})
=
-
k_1k_2
\hat{\Psi}(\mathbf{k}),
\end{equation}
where $k^2 = k_1^2+k_2^2$. 
Eliminating the lensing potential gives
\begin{equation}
\begin{pmatrix}
\hat{\gamma}_1 \\
\hat{\gamma}_2
\end{pmatrix}
=
\frac{1}{k^2}
\begin{pmatrix}
k_1^2-k_2^2 \\
2k_1k_2
\end{pmatrix}
\hat{\kappa}.
\end{equation}
The inversion may therefore be written as
\begin{equation}
\label{eq:KS fourier}
\hat{\kappa}(\mathbf{k})
=
\frac{1}{k^2}
\begin{pmatrix}
k_1^2-k_2^2 &
2k_1k_2
\end{pmatrix}
\begin{pmatrix}
\hat{\gamma}_1 \\
\hat{\gamma}_2
\end{pmatrix},
\end{equation}
which follows from multiplying the previous equation by $(k_1^2-k_2^2,\ 2k_1k_2)$ and using $(k_1^2-k_2^2)^2+(2k_1k_2)^2=k^4$. Equation~(\ref{eq:KS fourier}) does not determine the $\mathbf{k}=0$ mode, i.e., the mean convergence. 

Since a product in Fourier space corresponds to a convolution in real space, Equation~(\ref{eq:KS fourier}) becomes a convolution of the shear with two kernels, $D_1$ and $D_2$, which are the real-space forms of the factors $(k_1^2-k_2^2)/k^2$ and $2k_1k_2/k^2$ \citep{KaiserSquires_1993, Bartelmann_Schneider_2001}.
Transforming back into real space therefore yields
\begin{equation}
\label{eq:kappa int}
\kappa({\theta})
=
-
\frac{1}{\pi}
\int
\left[
D_1({\theta}-{\theta}')
\gamma_1({\theta}')
+
D_2({\theta}-{\theta}')
\gamma_2({\theta}')
\right]
d^2\theta'
+
\kappa_0,
\end{equation}
where
\begin{equation}
D_1({\theta})
=
\frac{\theta_1^2-\theta_2^2}{\theta^4},
\qquad
D_2({\theta})
=
2\frac{\theta_1\theta_2}{\theta^4},
\end{equation}
and $\kappa_0$ is the undetermined mean ($\mathbf{k}=0$) value: a uniform sheet of mass produces no shear, so it cannot be recovered from the shear signal. This is the mass-sheet degeneracy \citep{Falco1985, Bartelmann_Schneider_2001}, discussed further in Section~\ref{subsection:elip}. In polar coordinates, with $\boldsymbol{\theta}-\boldsymbol{\theta}'=|\boldsymbol{\theta}-\boldsymbol{\theta}'|(\cos\varphi,\sin\varphi)$, the kernels are $D_1=\cos2\varphi/|\boldsymbol{\theta}-\boldsymbol{\theta}'|^2$ and $D_2=\sin2\varphi/|\boldsymbol{\theta}-\boldsymbol{\theta}'|^2$, so that $-(D_1\gamma_1+D_2\gamma_2)$ is the tangential shear at $\boldsymbol{\theta}'$ with respect to $\boldsymbol{\theta}$, divided by the squared distance between them. The convergence at a point is thus the sum of the tangential shear around it, weighted by the inverse square of the distance.
The kernels $D_1$ and $D_2$ are fixed analytical functions, while the shear components $\gamma_1$ and $\gamma_2$ are the observational quantities inferred from the measured galaxy shapes. The convergence field $\kappa$ is then obtained by evaluating Equation~(\ref{eq:kappa int}).
\subsection{Ellipticity and reduced shear}
\label{subsection:elip}
The observable quantity in WL is not the shear itself, but rather the ellipticity of background galaxies. We define the ellipticity as
\begin{equation}
e
=
\frac{a-b}{a+b},
\end{equation}
where $a$ and $b$ are the semi-major and semi-minor axes of the observed image, respectively.
For a purely lensing-induced distortion, the observed ellipticity is related to the reduced shear, $g$, by:
\begin{equation}
g \equiv \frac{\gamma}{1-\kappa}.
\label{eq:reduced shear}
\end{equation}
In the WL limit, where $\kappa \ll 1$, the reduced shear satisfies $g \simeq \gamma$. The observed ellipticity of a galaxy may then be approximated by
\begin{equation}
e_{\mathrm{obs}}
\simeq
e_{\mathrm{int}}
+
\gamma,
\end{equation}
where $e_{\mathrm{int}}$ is the intrinsic galaxy ellipticity.
Since intrinsic galaxy orientations are approximately random, averaging ellipticities over sufficiently large galaxy samples suppresses the intrinsic contribution and yields an estimator for the local shear field:
\begin{equation}
\langle e \rangle
\simeq
\gamma.
\label{eq:average shear}
\end{equation}
In practice, in our work the field of view is divided into spatial cells within which galaxy ellipticities are averaged. The choice of cell size is a trade-off between resolution and noise: the uncertainty of the averaged ellipticity in a cell is about $\sigma_e/\sqrt{N}$, where $\sigma_e$ is the width of the distribution of the intrinsic shapes of its $N$ galaxies, such that smaller cells give more detail but noisier shear estimates. The convergence is then obtained from the shear estimates through the Kaiser--Squires inversion (Section~\ref{subsec:KS inversion technique}).
As mentioned, the additive constant $\kappa_0$ introduced in
Equation~(\ref{eq:kappa int}) reflects the mass-sheet
degeneracy. More generally, the transformation
\begin{equation}
\kappa'
=
\lambda\kappa
+
1-\lambda
\end{equation}
for any constant $\lambda$ leaves the reduced shear invariant \citep{Bradac2004}. WL therefore constrains primarily the relative convergence distribution, rather than its absolute normalisation.

\section{Observations and Background Source Selection}
\label{sec:data}

Note that the methodology developed in this work and outlined in Sections \ref{sec:data}--\ref{sec:reconstruction} is illustrated first using Abell 2744 (A2744) as the primary example. The same analysis was subsequently applied to the rest of the PEARLS sample: MACS0416, MACS1149, \emph{El Gordo}, RMJ1212, G165, and CLIO, whose results are then shown in Section \ref{sec:Results}. A summary of the observational datasets and source statistics used for all seven clusters is presented in Table~\ref{tab:cluster_data}. Throughout this section, A2744 is used to demonstrate the data products and source-selection procedure required by the WL pipeline.

\begin{table*}
\centering
\caption{Galaxy clusters analysed in this work. We also show their redshift ($z_{\rm cl}$), and the datasets used for the WL reconstruction. A2744 data were obtained from the UNCOVER survey \citep{Bezanson2024, Weaver_2024}, and of the other six clusters from the PEARLS survey \citep{Windhorst2023PEARLS}. The Initial Sources column details the number of entries of the original source catalogue (for MACS0416 and MACS1149, within the part of the mosaic used for the analysis). The Final Sources counts correspond to the background-galaxy samples after applying the selection criteria described in Section~\ref{sec:Source selection}; $n_{\rm s}$ is the average number density of the background sources (their number divided by the area of the F200W field used in the analysis) and $\tilde{z}_s$ is their median photometric redshift.}
\label{tab:cluster_data}
\begin{tabular}{lcccccccc}
\hline
Cluster &
$z_{\rm cl}$ &
Imaging Dataset &
WL Filter &
$z_{\rm phot}$ Selection &
Initial Sources &
Final Sources &
$n_{\rm s}$ (arcmin$^{-2}$) &
{$\tilde{z}_s$} \\
\hline
A2744 & 0.308 & UNCOVER & F200W & $0.7<z<5$ & 61\,648 & 16\,192 & 332 & 2.08 \\
MACS0416 & 0.396 & PEARLS & F200W & $0.8<z<5$ & 16\,199 & 7\,057 & 303 & 2.18 \\
MACS1149 & 0.544 & PEARLS & F200W & $0.8<z<5$ & 14\,771 & 3\,992 & 188 & 2.09 \\
\emph{El Gordo} & 0.87 & PEARLS & F200W & $1<z<5$ & 2\,932 & 714 & 136 & 2.38 \\
RMJ1212 & 0.35 & PEARLS & F200W & $0.7<z<5$ & 4\,696 & 1\,339 & 127 & 2.22 \\
G165 & 0.35 & PEARLS & F200W & $0.8<z<5$ & 8\,340 & 2\,359 & 172 & 2.22 \\
CLIO & 0.42 & PEARLS & F200W & $0.8<z<5$ & 5\,750 & 1\,620 & 154 & 2.24 \\
\hline
\end{tabular}
\end{table*}

\subsection{Observational data}

For A2744, we use the F200W image obtained with JWST/NIRCam as part of the UNCOVER survey (programme 2561; PIs: Labb\'e \& Bezanson, \citealt{Bezanson2024, Weaver_2024}). The image is accompanied by the corresponding PSF, source catalogue, and segmentation map provided by the UNCOVER public data release. The F200W mosaic, which originally has a pixel scale of $0.02''$ pixel$^{-1}$, has been rebinned here by $2\times2$ to match the $0.04''$ grid of the catalogue and the segmentation map.

For the other six clusters we use JWST/NIRCam imaging, specifically the F200W band obtained as part of the Prime Extragalactic Areas for Reionization and Lensing Science (PEARLS) project \citep{Windhorst2023PEARLS}. The mosaics were produced following the methodology first described by \citet{Koekemoer2011}, including updates for JWST. The photometric catalogues and segmentation maps were constructed from PEARLS data products using SExtractor \citep{sextractor} for the six clusters.

All seven clusters are analysed with the UNCOVER F200W PSF; the effect of this choice on the PEARLS mosaics is tested in Section~\ref{sec:psf test} and shown to be negligible. The datasets are summarised in Table~\ref{tab:cluster_data}.

The JEWELS WL pipeline requires four primary inputs: a science image, the corresponding PSF (although this can also be measured directly from the image), a photometric source catalogue, and a segmentation map identifying individual objects. Photometric redshifts and source properties are used both for background-galaxy selection and for quality filtering prior to shape measurements.

\subsection{Background-source selection}
\label{sec:Source selection}

\begin{figure*}
    \centering
    \includegraphics[width=\textwidth]{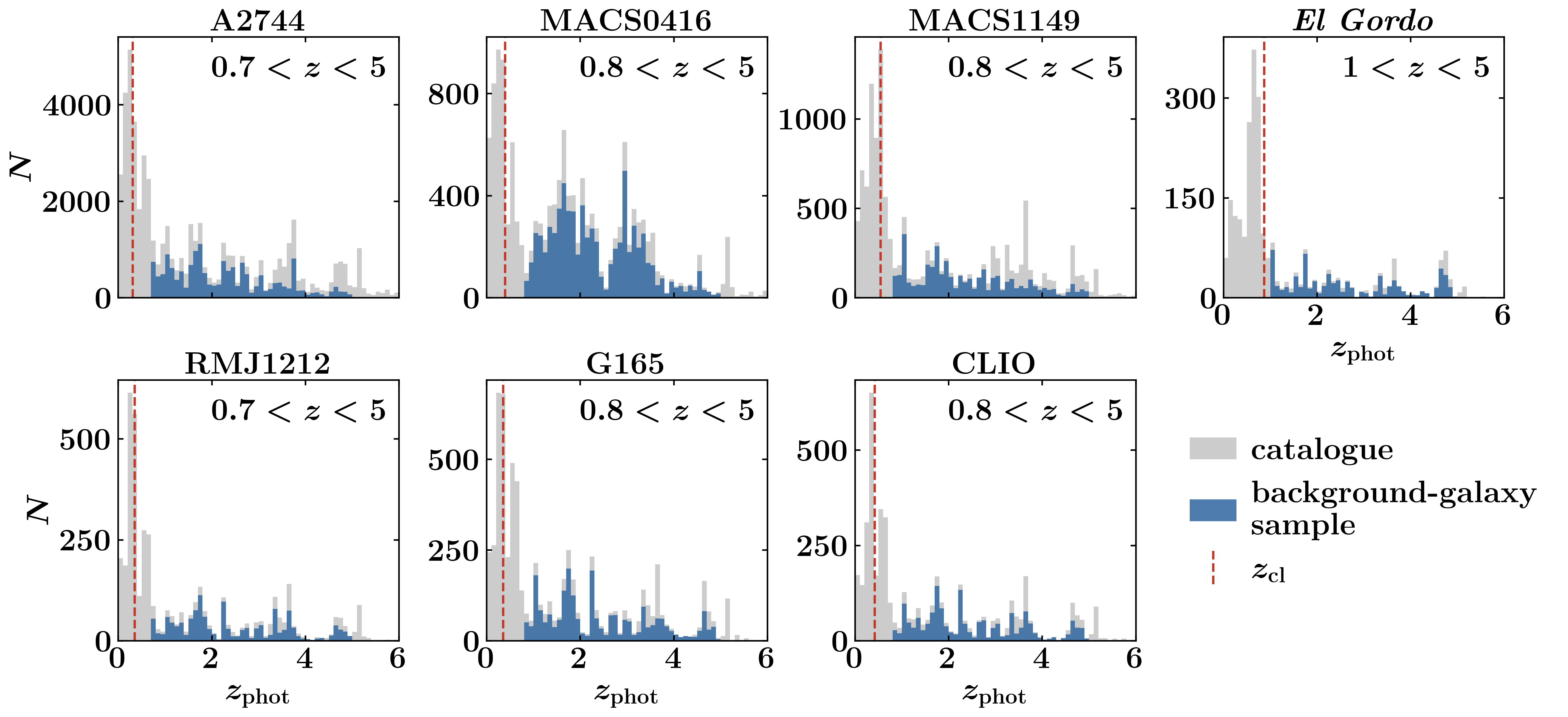}
    \caption{
    Photometric-redshift distributions of the full (`initial') source catalogues (grey) and of the background-galaxy samples (blue) for each of the seven clusters. The adopted redshift range for each background-galaxy sample is indicated in each panel, and the vertical dashed line marks the redshift of the cluster.
    }
    \label{fig:redshift_distributions}
\end{figure*}

Reliable WL measurements require a source population located behind the lensing cluster. A2744, for example, lies at a redshift of $z=0.308$, and we select galaxies with photometric redshifts satisfying $0.7 < z_{\rm phot} < 5$. The lower limit reduces contamination from cluster members and foreground galaxies, while the upper limit mitigates the impact of potentially unreliable high-redshift photometric solutions. For the six clusters from PEARLS, redshift thresholds were adjusted according to the depth and characteristics of the corresponding photometric catalogues. Figure~\ref{fig:redshift_distributions} shows the redshift distribution of the background sources for all seven clusters.

To further refine the background-galaxy sample of A2744, we use only objects with \texttt{use\_phot}=1 in the UNCOVER catalogue \citep{Weaver_2024}, which excludes stars, artefacts (e.g. near saturated stars and their diffraction spikes), objects within $3''$ of the bright cluster galaxies, and objects with a signal-to-noise ratio (S/N) below 3 in the stacked long-wavelength (F277W+F356W+F444W) image.

For all seven clusters, based on initial tests, we remove sources with small segmentation areas to ensure robust shape measurements: 20 pixels or fewer for A2744, and 11 pixels or fewer for the PEARLS clusters, whose samples are smaller. We also require S/N $>$ 4 in F200W. A similar cut was used, for example, by \citet{Harvey_2024} (S/N $>$ 4.4). After applying all selection criteria, the final background-source catalogue for A2744 contained 16,192 galaxies.

For the six clusters from PEARLS, stars were removed by adopting \texttt{CLASS\_STAR\_200}$<0.9$ instead of the UNCOVER flags, and the S/N was computed from \texttt{FLUX\_AUTO\_200}/\texttt{FLUXERR\_AUTO\_200} (for A2744, from \texttt{f\_f200w}/\texttt{e\_f200w}). The resulting source samples are summarised in Table~\ref{tab:cluster_data}.

% \FloatBarrier

% \FloatBarrier

% \FloatBarrier

\section{Shape Measurement}
\label{sec:shape_pipeline}

\subsection{PSF-corrected shape measurements}
\label{sec:Deconvolution}

Images observed through a telescope are blurred by the PSF, so that ellipticities for background galaxies measured directly would be biased \citep{KSB_1995}. Instead, we model here each source as an elliptical S\'ersic profile \citep{Sersic_1963} convolved with the JWST/NIRCam PSF, and fit this model to the image (forward modelling). 

For this procedure, as mentioned, we use the empirical F200W PSF of the UNCOVER data release. This PSF is constructed from stars \citep{Weaver_2024}, on the same $0.04''$ grid as our images\footnote{We verified that it has the same width as the PSF we obtained by stacking the stars in our binned F200W image of A2744 (FWHM of about two pixels). }. Note, F200W is only marginally sampled at $0.04''$. However, our shear calibration and end-to-end test (Sections~\ref{sec:calibration} and \ref{sec:end-to-end}) use simulated galaxies convolved with the same PSF and using the same pixel scale, so the effect of the sampling on the measured ellipticities is included in the calibration.

For the intrinsic profile for each galaxy we assume
\begin{equation}
I(R) = I_0 \exp\left[-b_n\left(\frac{R}{R_{\rm e}}\right)^{1/n}\right],
\qquad
R^2 = x'^2 + \frac{y'^2}{(1-\epsilon)^2},
\end{equation}
where $(x', y')$ are coordinates with respect to the centre of the galaxy, $(x_0, y_0)$, and rotated by position angle $\phi$, so that $x'$ lies along the major axis, $\epsilon = 1 - b/a$ is the ellipticity, $n$ is the S\'ersic index, and $R_{\rm e}$ is the effective radius along the major axis. The constant $b_n$ is defined such that $R_{\rm e}$ encloses half of the total light; we compute it with the asymptotic expansion of \citet{Ciotti1999}, which is accurate to better than $10^{-3}$ over the range of $n$ allowed in the fit. The profile is truncated at $R = 5R_{\rm e}$. The effective radius is not fitted directly; the size of the model is described by $r_{1/2}$, the radius along the major axis at which the intensity drops to half of its central value, which is related to the effective radius by $R_{\rm e} = r_{1/2}\,(b_n/\ln 2)^n$.

Each source is fitted in a square cutout of half-width $3a_{\rm cat}$ around its catalogue position, where $a_{\rm cat}$ is the semi-major axis from the catalogue. Pixels that the segmentation map assigns to other sources are set to zero, and Gaussian noise with the mean and rms of the local background is added. 

The model is convolved with the PSF, and both the model and the cutout are normalised to their peak, so that the flux is not a free parameter. The six free parameters $(\epsilon, r_{1/2}, \phi, n, x_0, y_0)$ are found by non-linear least squares (\texttt{scipy.optimize.least\_squares}), minimising the sum of the squared differences between the model and the cutout over all pixels, within the bounds
\begin{equation}
\begin{aligned}
&0 \le \epsilon \le 0.95, \qquad
 \max(0.15\,{\rm px},\,0.1\,a_{\rm cat}) \le r_{1/2} \le 3\,a_{\rm cat},\\
&|\phi| \le \pi/2, \qquad
 0.4 \le n \le 6,
\end{aligned}
\end{equation}
with the centre allowed to move by $\max(2\,{\rm px},\,0.5\,a_{\rm cat})$ around the catalogue position. The fit starts from the catalogue shape ($r_{1/2} = a_{\rm cat}$) and from the flux-weighted centroid of the cutout.

The best-fit $\epsilon$ and $\phi$ give the ellipticity $e = (a-b)/(a+b) = \epsilon/(2-\epsilon)$, with components $e_1 = e\cos 2\phi$ and $e_2 = e\sin 2\phi$. These are corrected for the response of the fit to an applied shear, measured on mock galaxies in bins of S/N as described in the following subsection, and are then averaged in cells to estimate the shear that enters the Kaiser--Squires inversion (Section~\ref{sec:reconstruction}).

\subsection{Shear calibration}
\label{sec:calibration}

In Section \ref{sec:Deconvolution} we describe the procedure to measure the shape of the galaxies. Real galaxies, however, do not necessarily follow S\'ersic profiles exactly, and the images also contain noise. As a result, the measured ellipticities are biased estimators of the shear. Since the shear is estimated from the mean ellipticity of many galaxies (Equation~\ref{eq:average shear}), we need to correct for the bias of this mean. We measure it with simulated galaxies: Each simulated galaxy is sheared by a known amount and measured in the same way as the real data, and the mean of the measured ellipticities is then compared with the applied shear, following the standard parametrisation
\begin{equation}
\langle e_i \rangle_{\rm meas} = (1 + m)\,\langle e_i \rangle_{\rm true} + c_i, \qquad i = 1, 2,
\end{equation}
where $m$ is the multiplicative and $c_i$ the additive bias.

The simulated galaxies are based on the A2744 source sample. Each simulated galaxy is a copy of a real galaxy: it has the same S/N and catalogue size (as observed, i.e., including the magnification by the cluster), and the S\'ersic index and size that our fit finds for real galaxies of similar S/N and catalogue size. Intrinsic ellipticities are drawn from the fitted ellipticities of bright galaxies (S/N $\ge 30$) with random orientations. Each galaxy is used twice, rotated by $90^\circ$, which reverses the signs of $e_1$ and $e_2$, so that the intrinsic shapes cancel in the mean. We generate 2000 such pairs, sheared by $g = (0, 0)$, $(0.1, 0)$ and $(0, 0.1)$, convolved with the F200W PSF and planted in simulated images to which Gaussian noise is added, at the S/N of the corresponding real galaxy. They are then processed with the same catalogue-like inputs and the same shape measurement as the real data.

The biases are measured in bins of the S/N of the catalogue flux. In each bin, $c_i$ is the mean ellipticity of the unsheared galaxies, and $m$ follows from how much the mean ellipticity changes when the shear is applied. We measure $m$ separately for $e_1$ (from the set sheared by $g = (0.1, 0)$) and for $e_2$ (from $g = (0, 0.1)$); the two agree within their uncertainties, and we use their average. The results are listed in Table~\ref{tab:calibration}; the uncertainties are obtained from a bootstrap over the galaxy pairs.
The additive biases are small ($|c_i| \lesssim 0.02$) and change sign from bin to bin, so they largely cancel when the galaxies of a cell are averaged; they are nevertheless subtracted in the correction below. In contrast, the multiplicative bias is significant at all S/N, ranging from $m \approx -0.12$ for the brightest galaxies to $m \approx -0.35$ at S/N $\approx 5$--10. Size and S/N are strongly correlated, and binning the same simulations by catalogue size gives a weaker trend ($m$ from $-0.27 \pm 0.07$ for the smallest to $-0.17 \pm 0.02$ for the largest galaxies); we therefore calibrate in bins of S/N. Each measured ellipticity is corrected according to the S/N bin of its galaxy,
\begin{equation}
e_i^{\rm corr} = \frac{e_i - c_i}{1 + m}.
\end{equation}
Since $m$ and $c_i$ were measured from averages over many galaxies, the correction does not make the ellipticity of an individual galaxy correct. It makes the mean of the corrected ellipticities an unbiased estimate of the shear, and only this mean is used (Equation~\ref{eq:average shear}).

\begin{table}
\centering
\caption{Shear calibration of the shape measurement (F200W, 0.04$''$ pixels), in bins of the detection S/N.}
\label{tab:calibration}
\begin{tabular}{cccc}
\hline
S/N & $m$ & $c_1$ & $c_2$ \\
\hline
4--5     & $-0.25 \pm 0.10$  & $-0.007$ & $-0.010$ \\
5--7     & $-0.35 \pm 0.08$  & $-0.019$ & $+0.012$ \\
7--10    & $-0.30 \pm 0.06$  & $+0.009$ & $-0.007$ \\
10--20   & $-0.22 \pm 0.02$  & $-0.004$ & $+0.001$ \\
20--50   & $-0.17 \pm 0.015$ & $+0.002$ & $-0.000$ \\
$>50$    & $-0.12 \pm 0.014$ & $+0.001$ & $-0.001$ \\
\hline
\end{tabular}
\end{table}

We find that the simulated galaxies reproduce the fitted sizes, S\'ersic indices and ellipticities of the real galaxies well at S/N $\gtrsim 10$. At lower S/N the simulated galaxies are less realistic compared to real low-S/N galaxies; they lack correlated noise, neighbouring sources and irregular morphologies, and therefore the calibration in these bins is correspondingly less certain. The same calibration result is applied to the other six clusters, which are imaged in the same filter and analysed on the same pixel scale. The calibrated ellipticities are those used to estimate the shear field described in the following section.

% \FloatBarrier

% \FloatBarrier

\section{WL Reconstruction}
\label{sec:reconstruction}

\subsection{Shear field reconstruction}
\label{sec:Shear field measurement}

The shear field was estimated by spatially averaging the measured galaxy ellipticities across the field of view. For A2744, the image was divided into a $37 \times 32$ grid, corresponding to a typical cell size of approximately $23.25'' \times 20.48''$ ($105\times93$\,kpc). This choice provides an average of $\sim 44$  galaxies per cell (standard deviation 15), sufficient for the statistical approximation of Equation~\ref{eq:average shear} ($\langle e \rangle
\simeq
\gamma$). Cells containing fewer than eight galaxies were assigned zero shear, i.e., they do not contribute to the Kaiser--Squires inversion, like the area outside the field. In A2744 these are 21 of the 371 cells, almost all at the edges of the field; their effect on the convergence is discussed in Section~\ref{sec:Mass map measurement}.

Within each cell, the calibrated ellipticity components (Section~\ref{sec:calibration}) were averaged with weights $w = 1/\sigma^2$, where $\sigma^2 = \frac{1}{2}[{\rm var}(e_1) + {\rm var}(e_2)]$ is the variance of the calibrated ellipticities of all background galaxies in the same S/N bin (see Table~\ref{tab:calibration}). This variance contains both the intrinsic shape scatter and the measurement noise, i.e., it is the noise of a galaxy as a shear estimator, and inverse-variance weights minimise the noise of the cell average \citep[e.g.][]{Okabe_Umetsu2008, Gatti2021}. Estimating the variance empirically from groups of similar galaxies follows \citet{Okabe_Umetsu2008}, who used neighbouring galaxies in size and magnitude, and \citet{Gatti2021}, who used bins of S/N and size; here we bin in S/N only. The weights depend only on the S/N and not on the measured shapes, so they do not bias the shear, and the cluster shear itself contributes only 2--5 per cent of the variance in each bin. Repeating the end-to-end test of Section~\ref{sec:end-to-end} with equal weights gives nearly identical maps (the correlation with the input convergence changes by 0.004).
The resulting mean ellipticity components, $\langle e_1 \rangle$ and $\langle e_2 \rangle$, were used as estimators of the local reduced shear. The shear amplitude and orientation were then computed as

\begin{equation}
\langle g \rangle =
\sqrt{\langle e_1 \rangle^2 + \langle e_2 \rangle^2}
\end{equation}
and
\begin{equation}
\langle \phi \rangle
=
\frac{1}{2}
\,\mathrm{atan2}
\left(
\langle e_2 \rangle,
\langle e_1 \rangle
\right),
\end{equation}

respectively.

\begin{figure*}
    \includegraphics[width=\textwidth]{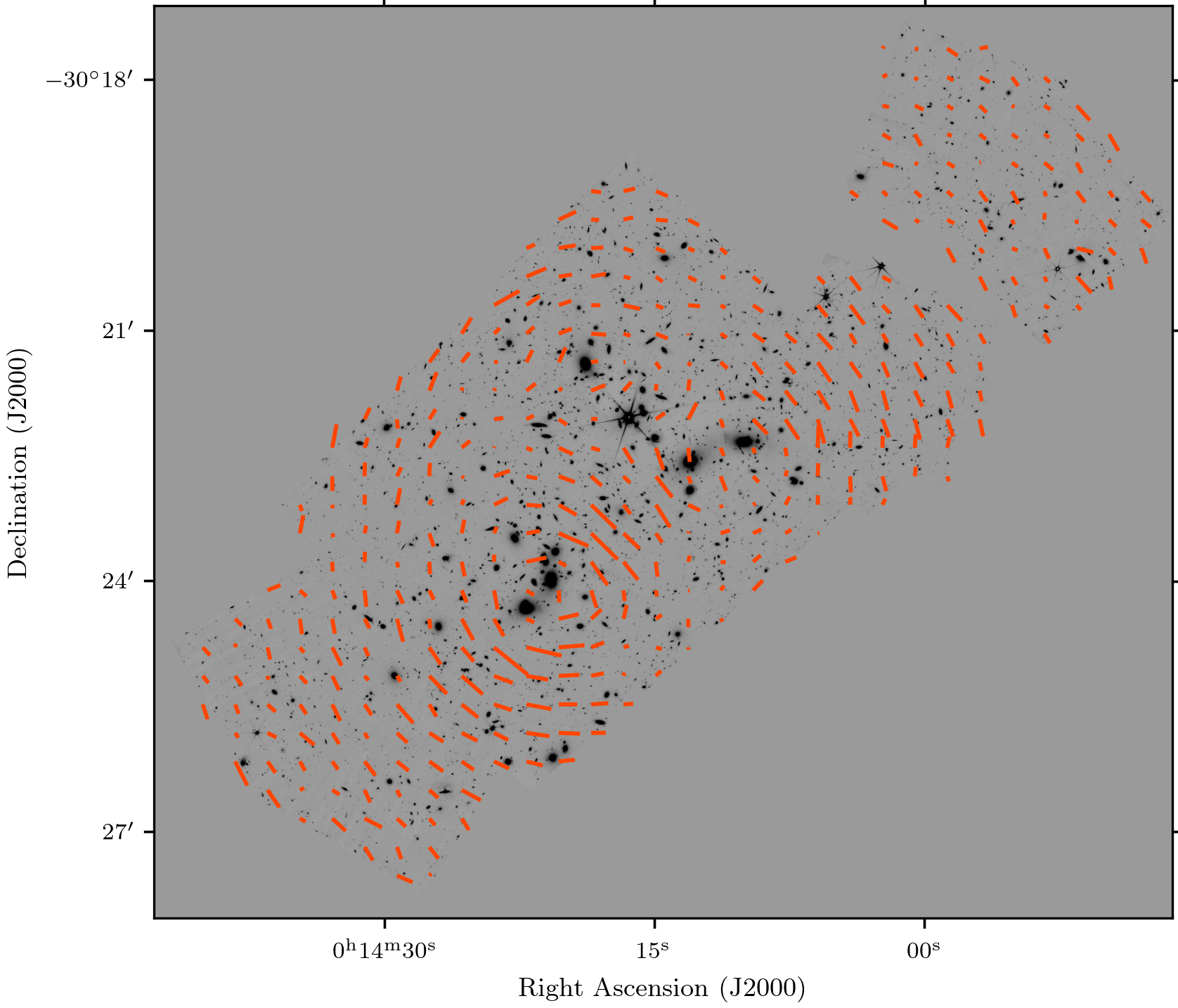}
    \caption{\small The average measured shear field of the galaxy cluster A2744 overlaid on the JWST F200W image from UNCOVER. The length of each orange line is proportional to the shear's strength $\langle g \rangle_{ij}$ and the angle matches $\langle \phi \rangle_{ij}$, in the corresponding grid cell. Notice how the shear lines encircle the main substructures of the cluster.}
    \label{fig:A2744 shear field}
\end{figure*}

The resulting shear map for A2744 is shown in Figure~\ref{fig:A2744 shear field}. The plotted line segments represent the major axes of the distortion ellipses, with lengths proportional to the local shear amplitude and orientations given by $\langle \phi \rangle$. A clear tangential alignment pattern is visible around the cluster centre, consistent with the expected WL signal. This coherent alignment provides direct evidence for the underlying gravitational potential and motivates the subsequent reconstruction of the convergence field.

\subsection{Convergence reconstruction}
\label{sec:Mass map measurement}

\begin{figure*}
    \includegraphics[width=\textwidth]{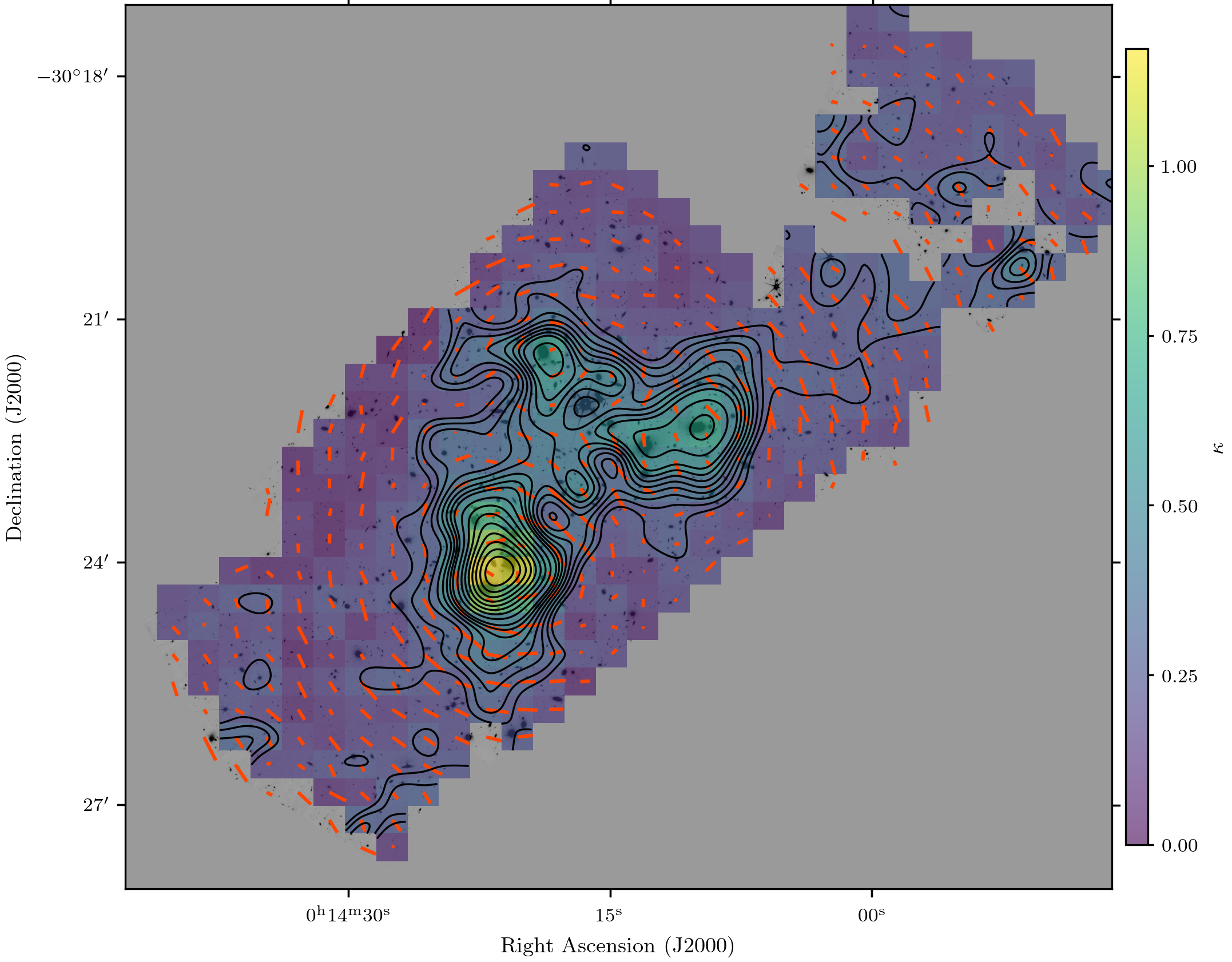}
    \caption{\small The reconstructed convergence map of A2744 on top of the JWST F200W image from UNCOVER, with its contours (black) and the shear lines of Figure~\ref{fig:A2744 shear field} (orange) overplotted. The minimum of $\kappa$ is set to zero and the contours start at $\kappa=0.24$ and are spaced by 0.04 up to $\kappa=0.52$ and by 0.08 above; they are drawn on a cubic interpolation of the cell map, which smooths them but does not improve the resolution of one cell. A cell with $\kappa=1$ contains $2.3\times10^{13}\,M_\odot$ ($\Sigma_c\mathcal{J}$).}
    \label{fig:A2744 kappa}
\end{figure*}

The final objective of the JEWELS pipeline is the reconstruction of the projected convergence field, $\kappa({\theta})$, from the measured shear map. To achieve this, we implement the Kaiser--Squires inversion technique \citep{KaiserSquires_1993} described in Section~\ref{subsec:KS inversion technique}. The convergence field is obtained by numerically evaluating Equation~(\ref{eq:kappa int}) on the same $37\times32$ grid used for the shear-field reconstruction.
Because of the mass-sheet degeneracy (Section~\ref{subsection:elip}), the reconstruction is determined only up to an additive constant. When presenting the maps, we set the minimum of $\kappa$ within the field of view to zero. This choice is arbitrary: it would correspond to the `true' zero level, approximately, only in fields large enough to reach regions beyond the cluster, larger than the fields used here. For estimating the cluster masses, we therefore consider two choices of the zero point (Section~\ref{sec:Mass estimation}).
The resulting convergence map for A2744 is presented in Figure~\ref{fig:A2744 kappa}, with its contours and the shear lines overplotted. The reconstructed map reveals pronounced central mass concentrations associated with the cluster potential and reproduces the overall morphology expected from the tangential shear pattern shown in Figure~\ref{fig:A2744 shear field}.
The inversion treats the averaged ellipticities as the shear (Equation~\ref{eq:average shear}), which holds where $\kappa \ll 1$. Closer to the cluster centre the galaxies measure the reduced shear $g = \gamma/(1-\kappa)$, which is larger than $\gamma$, so the inversion overestimates $\kappa$ there. Where $\kappa > 1$ (the strong-lensing region), this relation no longer holds. In A2744 this region is confined to the cluster core and covers only a small part of the field.
In principle, this bias may be reduced where $\kappa$ is not small by iterating Equation~(\ref{eq:reduced shear}), i.e., by computing $\gamma = g(1-\kappa)$ from the reconstructed $\kappa$ instead of assuming $\kappa\ll1$ and repeating the inversion; we leave this for future implementations.

In addition, the convergence at a point is obtained from the tangential shear around it, weighted by the inverse square of the distance (Section~\ref{subsec:KS inversion technique}). Since the shear is measured only within the observed field, the inversion assumes zero shear outside it and in cells with fewer than eight galaxies. Near the edges of the field a large part of the surrounding shear is therefore missing, and $\kappa$ is underestimated there. The same happens around cells with fewer than eight galaxies inside the field: they do not affect their own convergence, but they lower that of the surrounding cells, which matters where the shear is large, i.e., near the cluster core (as for example in RMJ1212, Section~\ref{sec:Results}). These effects are quantified with simulated data in Section~\ref{sec:end-to-end}.

% \FloatBarrier

\subsection{End-to-end test on simulated data}
\label{sec:end-to-end}

To test the full pipeline on a mass distribution that is known, we created simulated observations of a cluster and processed them exactly as the real data. As the input mass distribution we use a toy parametric model of A2744 composed of five pseudo-isothermal elliptical mass distributions (PIEMD; \citealt{Kassiola_andKovner1993PIEMD}) largely based on the strong-lensing model by \citet{Furtak_Zitrin_2023}, which provides the convergence and the shear at any position. 

About $23,700$ simulated galaxies were given random positions over the whole A2744 field (20 per grid cell on average; this is conservative for A2744, which has about twice as many, and comparable to the PEARLS clusters). As in Section~\ref{sec:calibration}, each simulated galaxy is a copy of a real background galaxy (flux S/N, catalogue size and redshift), with a S\'ersic index and size that that matches real galaxies of similar S/N and size. Each galaxy was lensed with the reduced shear of the model at its position and at its own redshift. Its image was convolved with the F200W PSF and created in a separate stamp on a simulated image of Gaussian noise, where its shape was measured as for the real galaxies (Section~\ref{sec:shape_pipeline}). The measured ellipticities, at the galaxies' positions, were then calibrated, weighted and averaged on the $37\times32$ grid, and the convergence was reconstructed exactly as for the real data (Section~\ref{sec:reconstruction}).

\begin{figure*}
    \includegraphics[width=\textwidth]{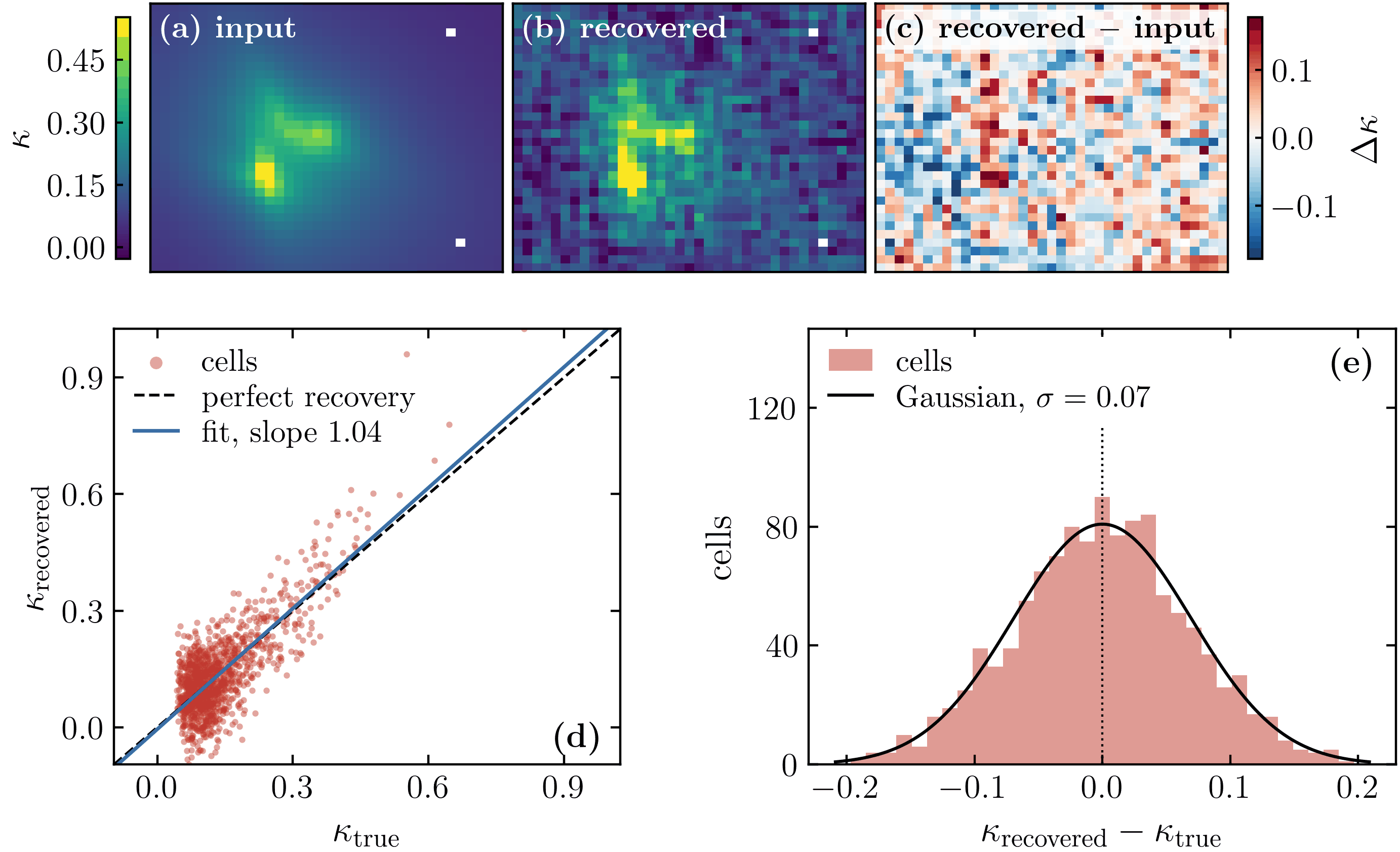}
    \caption{\small End-to-end test with simulated galaxies lensed by a known mass distribution (one of the three sets of galaxies described in \ref{sec:end-to-end}; its slope, 1.04, is within the scatter of the three sets, whose mean is $1.01 \pm 0.03$). (a) The input convergence, averaged in the cells of the $37\times32$ grid. (b) The convergence recovered by the pipeline. (c) The difference between the recovered and input convergence. (d) Recovered versus true convergence in every cell; the dashed line marks perfect recovery and the solid line is the best-fitting straight line. (e) Histogram of the differences per cell, with a Gaussian of the same mean and standard deviation. An additive constant was removed from the recovered map. The two white cells contain fewer than eight galaxies.}
    \label{fig:end-to-end}
\end{figure*}

The reconstruction gives $\kappa$ only up to an additive constant, so the recovered map can be shifted up or down by any amount. Before the comparison, we therefore shift it so that its mean over the field equals the mean of the true map; only differences in shape and amplitude then remain (the additive constant does not change the slope or the correlation; the mean is used because the minimum of the map can vary significantly). We compare the maps cell by cell by examining three relevant quantities: the slope of a straight line fitted to the recovered convergence against the true one of all cells with data (a slope of 1 means that the amplitude is recovered), their correlation coefficient (i.e., whether the pattern is recovered; the correlation is reduced by noise but not by an offset or a change of amplitude), and the root-mean-square (rms) difference per cell. The results are shown in Figure~\ref{fig:end-to-end}.

Since a single set of simulated galaxies gives one random realisation of the noise, we repeated the test with three independent sets (different positions, intrinsic shapes and image noise). The numbers below are the mean of the three, and the quoted uncertainty is their scatter.
The pipeline recovers the amplitude of the input convergence (slope of the recovered against the true convergence of the cells $1.01 \pm 0.03$), with a cell-by-cell correlation of 0.78 and an rms difference of 0.07 per cell. 

To see where these differences come from, we repeated the reconstruction in three simplified ways. First, with the input (lensed) ellipticities of the simulated galaxies instead of the fitted ones, i.e., with a perfect shape measurement: this improves the correlation only from 0.78 to 0.82 (rms 0.06), so most of the difference is not caused by the shape measurement. Second, with the exact shear $\gamma$ of the model in every cell, i.e., without galaxies and therefore without shape noise: the correlation is 0.95, and the slope is 0.86, because the inversion assumes zero shear outside the field (Section~\ref{sec:Mass map measurement}). Third, with the exact reduced shear $g = \gamma/(1-\kappa)$, which is what the galaxies measure and which is always larger than $\gamma$, significantly so where the convergence is high: the slope rises to 1.06 (correlation 0.92). In the full pipeline these two effects on the amplitude nearly cancel (slope 1.01). The remaining difference between the correlation of 0.92 with the exact reduced shear and 0.82 with perfect shapes is due to the random intrinsic shapes of the galaxies (the shape noise).
The underestimate caused by the finite field is common to direct inversions of data over a finite field and should be kept in mind when interpreting the absolute values of the convergence and the masses.

\subsection{Uncertainty estimation of the convergence maps}
\label{sec:Error estimation}

\begin{figure*}
    \centering
    \includegraphics[height=7.3cm]{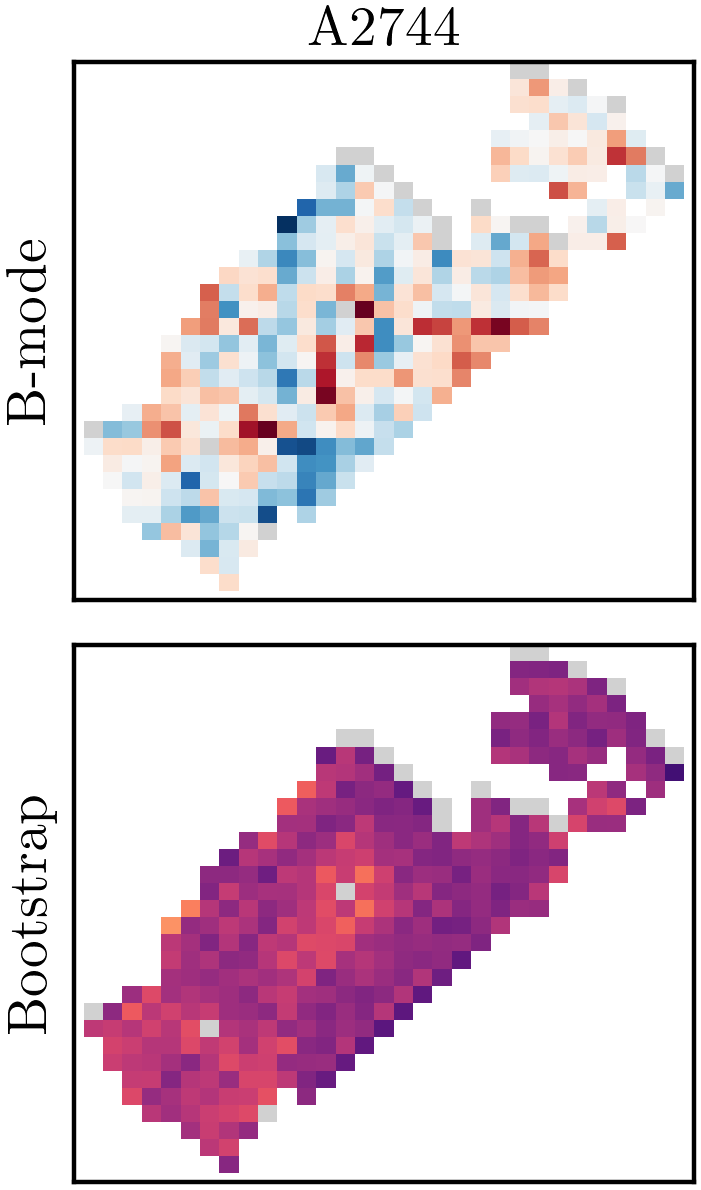}\hfill
    \includegraphics[height=7.3cm]{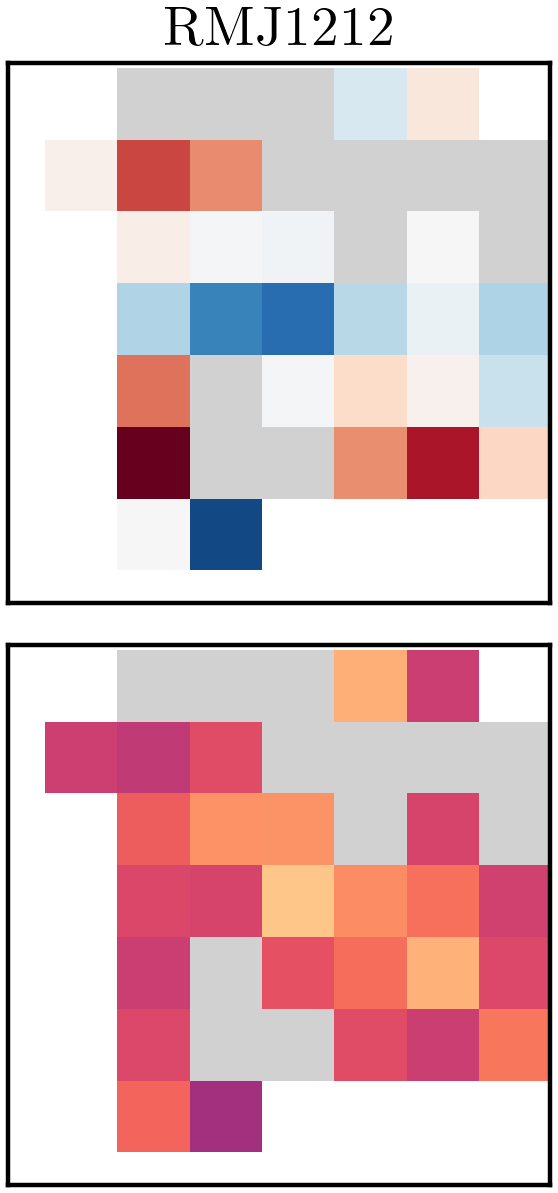}\hfill
    \includegraphics[height=7.3cm]{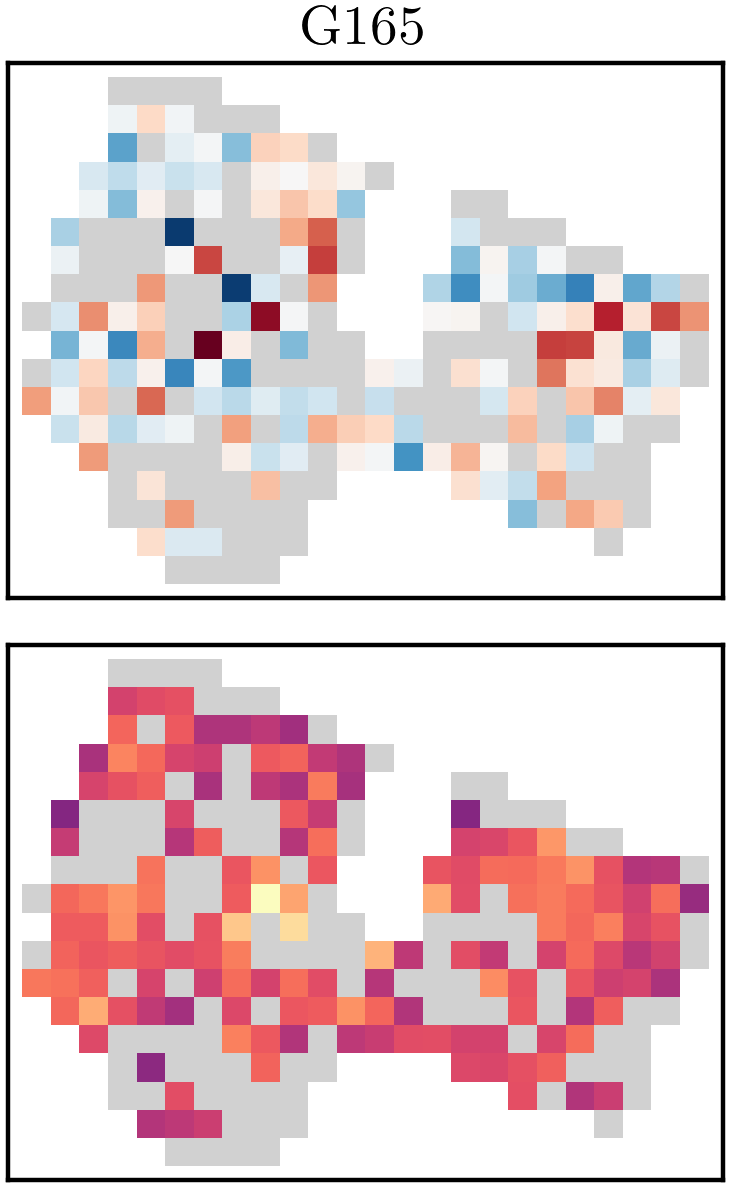}\hfill
    \includegraphics[height=7.3cm]{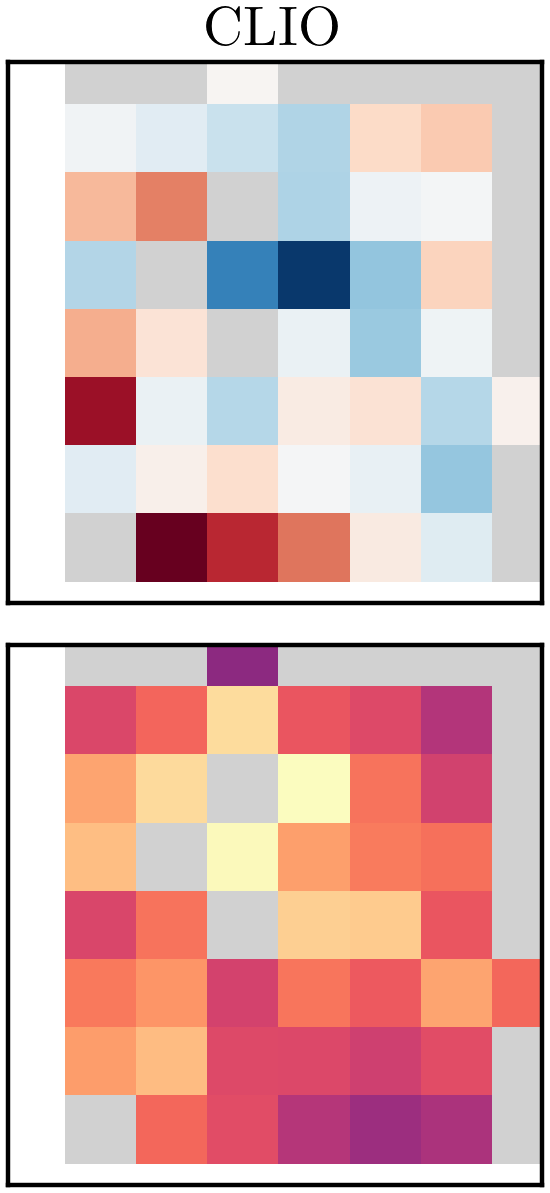}\hfill
    \includegraphics[height=7.3cm]{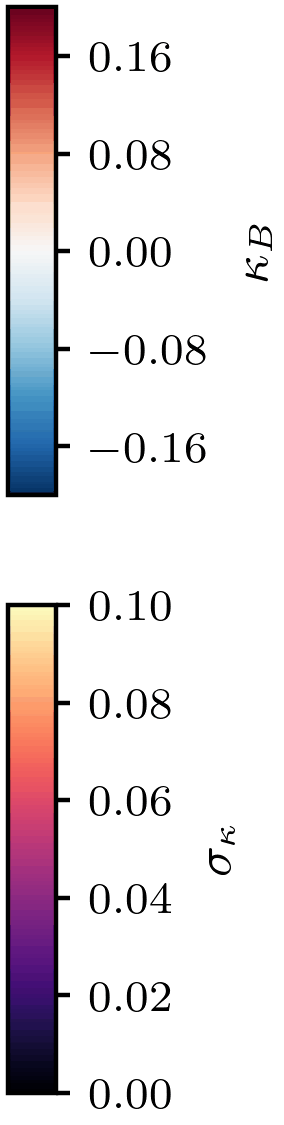}
    % NEW (second row): the three new PEARLS clusters, same colour scales as the first row
    \\[0.8em]
    \includegraphics[height=7.3cm]{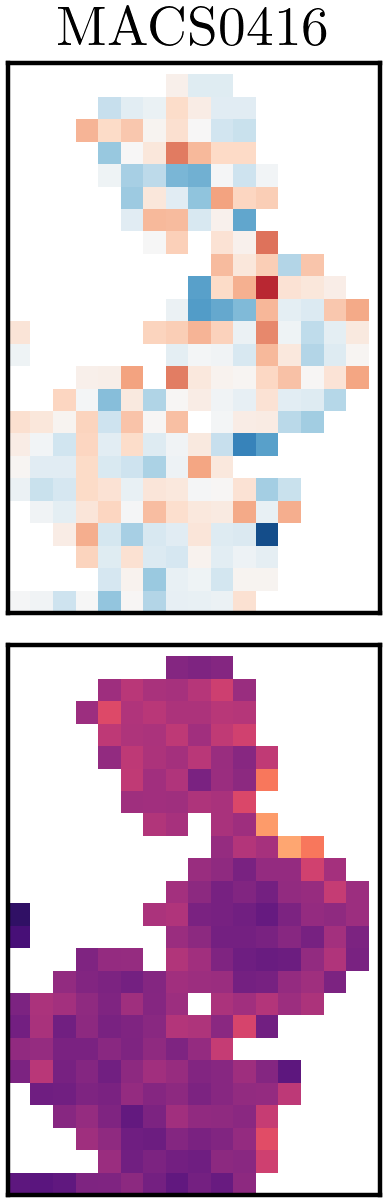}\hspace{1.2cm}
    \includegraphics[height=7.3cm]{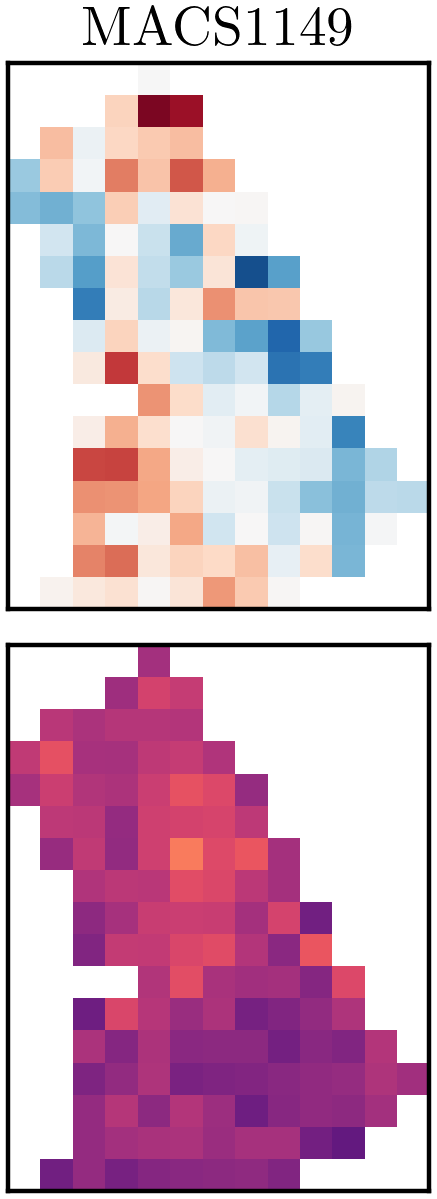}\hspace{1.2cm}
    \includegraphics[height=7.3cm]{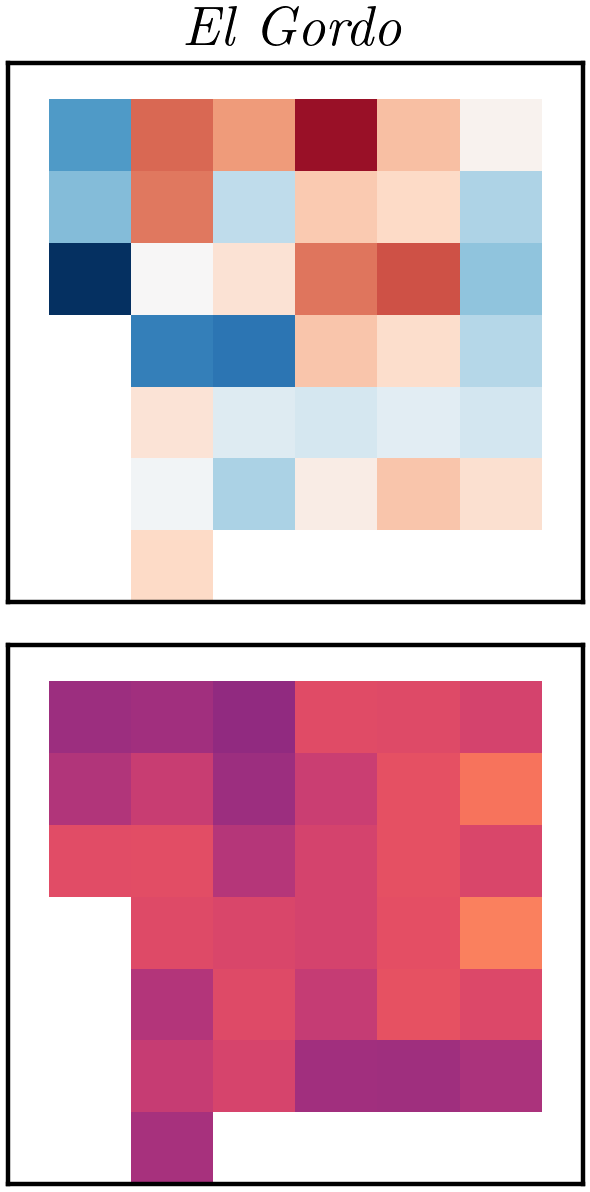}
    \caption{\small Uncertainty of the convergence maps of the seven clusters (as labelled, all with the same colour scales). In each panel, top: the B-mode convergence $\kappa_B$ (its mean subtracted), obtained by rotating all galaxy ellipticities by $45^\circ$. Bottom: the bootstrap uncertainty of each cell, $\sigma_{\kappa,ij}$ (before the factor 1.15, Section~\ref{sec:Error estimation}). Grey cells contain fewer than eight galaxies and are assigned zero shear; white areas lie outside the field of view. For RMJ1212 and CLIO, only the NIRCam module containing the cluster is shown.}
    \label{fig:error maps}
\end{figure*}

Next, we estimate the uncertainty of the convergence maps presented in this work.
The statistical uncertainty arises from the finite number of galaxies in each cell, whose intrinsic shapes are random, and from the noise of the individual shape measurements. We estimate it with two complementary methods: a bootstrap of the source galaxies and the B-mode convergence map (both shown for all seven clusters in Figure~\ref{fig:error maps}).

\textit{Bootstrap.} We generate 100 bootstrap realisations of the source catalogue, each obtained by drawing $N$ galaxies with replacement from the $N = 16{,}192$ sources of A2744 \citep[as in][]{Cha_2024}. Each realisation is processed through the full reconstruction: the inverse-variance weights, the shear field and the convergence map are recomputed. 
As in Section~\ref{sec:end-to-end}, we shifted each realisation so that its mean over the field equals that of the fiducial map, i.e., the map reconstructed from the original catalogue. This gives 100 values of the convergence in each cell, one from each realisation; their standard deviation is the uncertainty of the cell, $\sigma_{\kappa,ij}$. The median uncertainty is $\sigma_\kappa = 0.045$, with 68 per cent of the cells between 0.038 and 0.054. As expected, the uncertainty is larger in cells containing fewer galaxies.

\textit{B-mode map.} Gravitational lensing produces only an E-mode (curl-free) shear pattern, in which the shear is tangential around mass concentrations (Figure~\ref{fig:A2744 shear field}); the same pattern rotated by $45^\circ$ is a B-mode, which lensing does not produce. We therefore rotate every galaxy ellipticity by $45^\circ$, $(e_1, e_2) \rightarrow (-e_2, e_1)$, and apply the same reconstruction: the resulting B-mode convergence $\kappa_B$ should contain no lensing signal, while its shape noise is the same as in the E-mode map. Its scatter therefore provides an independent estimate of the noise, as used by \citet{Harvey_2024} for the uncertainty of their convergence map of A2744, and any coherent structure would indicate systematic errors. The B-mode map of A2744 shows no coherent structure (Figure~\ref{fig:error maps}), with a scatter of $\sigma_{\kappa_B} = 0.069$ across the cells.
This is somewhat larger than the uncertainty derived from the bootstrap procedure, and possibly caused by the cells with few galaxies (whose shear is set to zero) and the field edges which create an artificial B-mode.

\textit{Validation.} In the simulated data of Section~\ref{sec:end-to-end} the true error of the recovered map is known, so both the bootstrap and the B-mode error estimates can be compared with it. When the galaxies cover the whole field, the bootstrap uncertainty is about 12 per cent smaller than the true error (0.061 versus 0.069 per cell). The B-mode scatter of the same simulation, 0.065, is close to the true error, confirming that both methods measure the noise of the map. We therefore multiply all bootstrap uncertainties by 1.15 (rounded up from $0.069/0.061 = 1.13$); the signal-to-noise maps and the mass uncertainties given below include this correction.

\subsection{Resolution optimisation}
\label{sec:Source density and structure detection}

Since the reconstruction averages the galaxy ellipticities within cells, the cell size is a trade-off between spatial resolution and noise (Section~\ref{subsection:elip}).

An initial indication of this effect was obtained during the analysis of RMJ1212. We initially adopted a minimum threshold of five galaxies per cell in order to increase the spatial resolution of the reconstruction. However, the resulting convergence map showed spurious peaks driven by single cells. Inspection of the shear field revealed that a small number of galaxies with incorrectly recovered position angles had a disproportionate effect on the cell averages. Rather than correcting individual sources, we increased the minimum occupancy threshold to eight galaxies per cell, which sufficiently suppressed the influence of these outliers and restored the expected mass distribution. We therefore adopt eight galaxies per cell as the minimum requirement throughout this work.

After establishing this threshold, the remaining question is the optimal reconstruction resolution. To investigate this, we used A2744 as a test case due to its large number of background galaxies and its rich substructure. The cluster contains several distinct mass concentrations that provide a useful benchmark for assessing the ability of the reconstruction to resolve small-scale features.

\begin{figure*}
    \includegraphics[width=\textwidth]{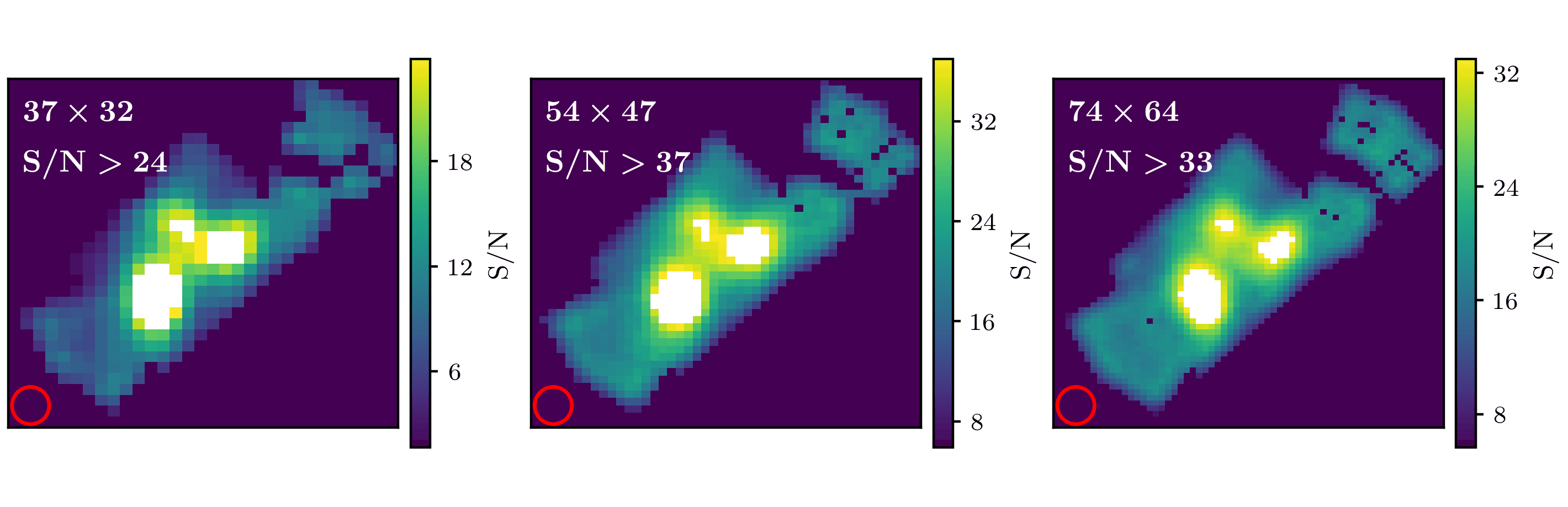}
    \caption{\small The effect of the cell size on the detection of the structures of A2744. Aperture signal-to-noise maps for the three grids: the convergence averaged within a circle of radius $35''$ (red circle), divided by the bootstrap noise of this average. Cells with S/N above the threshold indicated in each panel are white; the threshold is the minimum S/N at which the northern substructure appears as a concentration distinct from the core, so the white areas show which structures each grid separates. Left: $37\times32$ grid (fiducial), middle: $54\times47$, right: $74\times64$.}
    \label{fig:A2744 signal to noise}
\end{figure*}

Our fiducial reconstruction uses a $37\times32$ grid, corresponding to typical cell dimensions of approximately $23.25''\times20.48''$ and an average of 44 galaxies per cell. To investigate the impact of resolution, we additionally considered a $54\times47$ grid with approximately 21 galaxies per cell and a $74\times64$ grid with approximately 13 galaxies per cell. 
Visual inspection alone is insufficient for evaluating the quality of the resulting convergence maps. Instead, we constructed signal-to-noise maps by convolving each convergence reconstruction with a circular aperture of radius $35''$, corresponding to approximately 1.5 times the side length of a cell in the fiducial reconstruction. At each position, we calculated the mean convergence within the aperture and divided it by its uncertainty, obtained by averaging each bootstrap map (Section~\ref{sec:Error estimation}) in the same way and multiplying the scatter by 1.15. The resulting value was assigned to the central cell of the aperture, yielding the signal-to-noise maps shown in Figure~\ref{fig:A2744 signal to noise}. In Section~\ref{sec:Results} we also give, for each cluster, the aperture signal-to-noise ratio of its main peak above the typical (median) level of the averaged map, which reflects only the statistical significance of the detection, not the uncertainty of the masses.

The same aperture is used for all grids, so the noise of the averaged maps is nearly the same (0.017--0.019 in $\kappa$), and the maps differ mainly in how sharply the mass concentrations are resolved. The threshold indicated in each panel of Figure~\ref{fig:A2744 signal to noise} is the minimum signal-to-noise ratio at which the northern substructure appears as a concentration distinct from the core (24, 37 and 33 for the three grids). The substructure is therefore detected at all three resolutions and is not an artefact of a particular grid. The finer grids, however, come at the cost of noisier cells: the median uncertainty of a cell increases from 0.045 to 0.064 and 0.076, and the fraction of cells within the field with fewer than eight galaxies from 6 to 9 and 30 per cent. We therefore adopt the $37\times32$ grid for A2744, which resolves the main mass concentrations while keeping the noise of individual cells low.

\subsection{Mass estimation}
\label{sec:Mass estimation}

To estimate the projected mass associated with the reconstructed convergence field, we first compute the critical surface density using the cluster redshift and the median redshift of the selected background galaxies. The angular-diameter distances $D_l$, $D_s$, and $D_{ls}$ were calculated assuming the fiducial cosmology adopted throughout this work. For A2744, MACS0416, MACS1149, \emph{El Gordo}, RMJ1212, G165 and CLIO, the adopted background-galaxy median redshifts are 2.08, 2.18, 2.09, 2.38, 2.22, 2.22 and 2.24, respectively. We verified that the resulting mass estimates are only weakly sensitive to the precise choice of background redshift. To quantify this, we recomputed the masses with the mean of $D_{ls}/D_s$ over the background galaxies instead of its value at the median redshift: they increase by 2--4 per cent (7.5 per cent for \emph{El Gordo}), which is comparable to or smaller than their statistical uncertainties (Table~\ref{tab:masses}).

The projected mass is then computed from the convergence map according to

\begin{equation}
M
=
\Sigma_c
\sum_{i,j}
\kappa_{ij}
\mathcal{J},
\end{equation}

where $\kappa_{ij}$ is the convergence of cell $(i,j)$ (for the choice of its zero point, see below), the sum runs over the cells of the region considered, and $\Sigma_c$ is the critical surface density,
\begin{equation}
\Sigma_c = \frac{c^2}{4\pi G}\,\frac{D_s}{D_l D_{ls}},
\end{equation}
with $D_l$, $D_s$ and $D_{ls}$ the angular-diameter distances to the lens, to the source (at the median redshift $\tilde{z}_s$ of the background galaxies; Table~\ref{tab:cluster_data}) and from the lens to the source. $\mathcal{J}$ is the physical area associated with a reconstruction cell,

\begin{equation}
\mathcal{J}
=
D_l^2
\left(
\frac{p}{3600}
\right)^2
N_xN_y
\left(
\frac{\pi}{180}
\right)^2,
\end{equation}
with $p = 0.04''$ the pixel scale and $N_x \times N_y$ the number of pixels in a cell.
The mass of a single cell is therefore $\kappa_{ij}\Sigma_c\mathcal{J}$; its value for $\kappa=1$ is given in the caption of each convergence map.
We measure the mass in two types of regions. The first follows the reconstructed mass distribution: we select the cells with $\kappa > 0.30$ (with the minimum of the map set to zero) within the region of the cluster, which is the whole field for RMJ1212, G165, MACS0416 and \emph{El Gordo}, and the part of the field around the cluster for A2744, CLIO and MACS1149. The threshold lies above the typical level of the field, where the median convergence is 0.15--0.22 (0.29 for \emph{El Gordo}, whose small field is largely filled by the cluster), and at this level the relative uncertainty of a cell is 16--24 per cent (Section~\ref{sec:Error estimation}). This region does not assume a centre or a shape, which is an advantage for clusters without a clear centre, such as A2744 and G165, but it depends on the chosen threshold. The second region is a circle of fixed physical radius around the brightest cluster galaxy (BCG), $R = 250$ and 500\,kpc, which does not depend on a selection of cells and allows a direct comparison with other works at the same radius. Cells cut by the circle contribute only with the part of their area inside it (each cell is divided into $20\times20$ sub-cells), and only the part of the circle within the field of view is included.

The mass depends on the zero point of the convergence, which cannot be determined from the shear alone. We give the mass for two choices: with the minimum of the map set to zero, as in the convergence maps, and with the median convergence of the outer field (farther than 800\,kpc from the BCG) set to zero. The first choice sets only the lowest cell of the map to zero, i.e., it assumes that the cluster contributes positive convergence in all other cells, and therefore gives an upper limit, while the second assumes that the outer field contains no cluster mass and gives a lower limit, since the cluster still contributes there. We regard the range between the two as the systematic uncertainty of the zero point. The statistical uncertainty is the scatter of the mass over the bootstrap realisations (Section~\ref{sec:Error estimation}), computed with the same cells and the same zero-point choice, and multiplied by 1.15.

\begin{figure*}
    \centering
    \includegraphics[width=\textwidth]{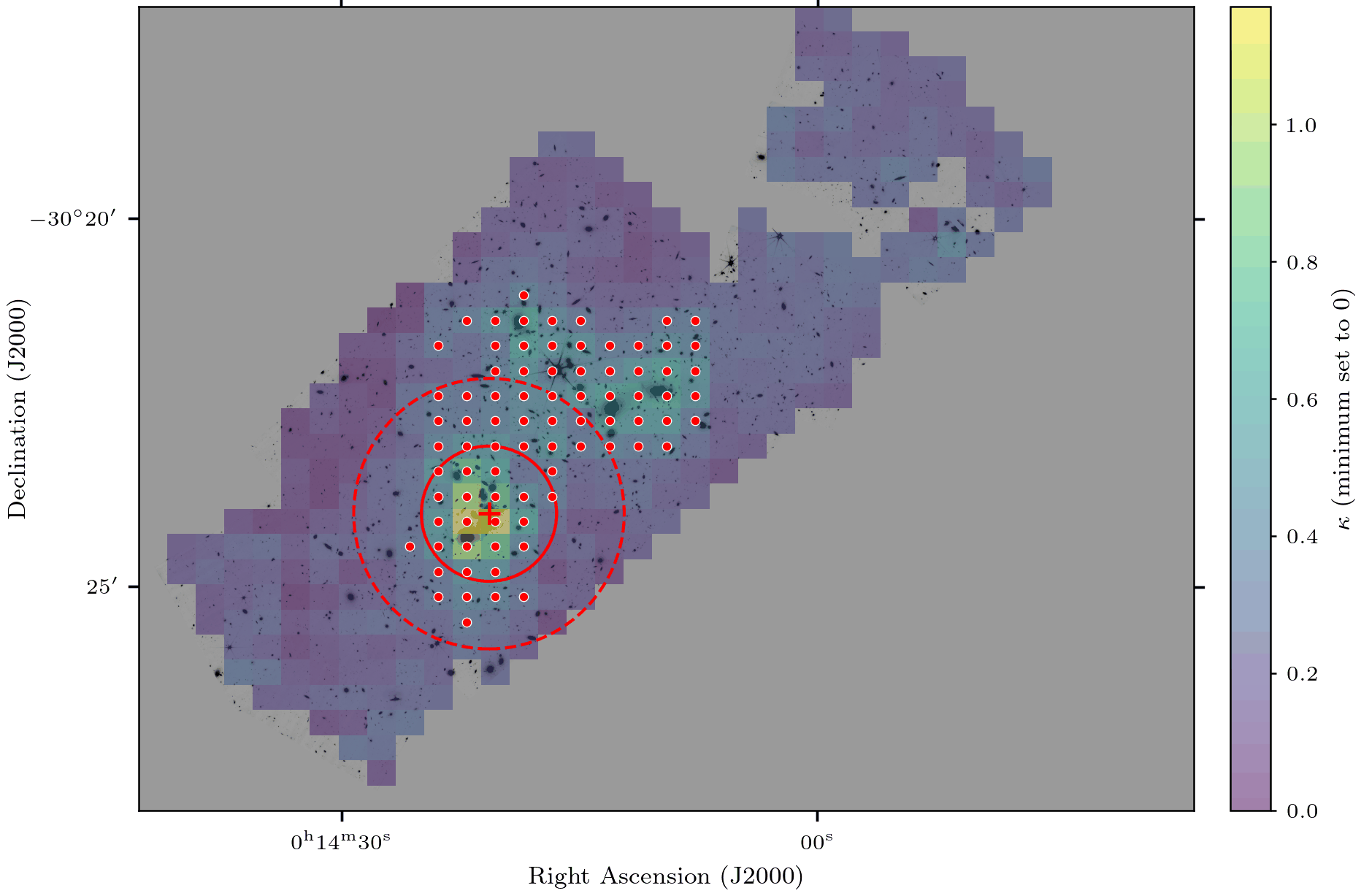}
    \caption{\small The convergence map of A2744 (minimum set to zero) on top of its image. The cells selected for the mass estimation ($\kappa > 0.30$) are marked in red, and the circles of radius 250\,kpc (solid) and 500\,kpc (dashed) around the BCG (cross) show the fixed-radius apertures. For elaboration, see Section~\ref{sec:Mass estimation}.}
    \label{fig:A2744 chosen mass cells}
\end{figure*}

The selected cells and the circles are shown in Figures~\ref{fig:A2744 chosen mass cells} and \ref{fig:chosen mass cells}, and the masses of both regions, for both choices of the zero point, are listed in Table~\ref{tab:masses}.

\begin{table*}
\centering
\caption{Projected masses, in $10^{14}\,M_\odot$, in the selected cells ($\kappa > 0.30$) and within a fixed radius $R$ around the BCG, for the two choices of the zero point of the convergence (minimum of the map set to zero / median of the outer field set to zero). $N_{\rm cells}$ is the number of selected cells, and in brackets the number of cells with at least eight galaxies. The uncertainties are statistical (bootstrap, multiplied by 1.15). The last column gives the fraction of the 500\,kpc circle within the field of view (the 250\,kpc circle lies within the field for all clusters, except 6 per cent of it for RMJ1212, 1 per cent for CLIO and 11 per cent for \emph{El Gordo}). For MACS1149 and \emph{El Gordo}, the outer field still contains cluster mass, and the values with the outer field set to zero are strong underestimates (Section~\ref{sec:Results}).}
\label{tab:masses}
\begin{tabular}{lcccccccc}
\hline
Cluster & \multicolumn{3}{c}{{selected cells}} & \multicolumn{2}{c}{$M(<250\,{\rm kpc})$} & \multicolumn{2}{c}{$M(<500\,{\rm kpc})$} & covered \\
 & {$N_{\rm cells}$} & {minimum $=0$} & {outer field $=0$} & minimum $=0$ & outer field $=0$ & minimum $=0$ & outer field $=0$ & (500\,kpc) \\
\hline
A2744   & 80 (350) & $8.71 \pm 0.52$ & $4.89 \pm 0.16$ & $2.83 \pm 0.14$ & $1.87 \pm 0.06$ & $6.54 \pm 0.53$ & $2.73 \pm 0.15$ & 100\% \\
MACS0416 & 15 (216) & $1.40 \pm 0.16$ & $0.90 \pm 0.06$ & $1.39 \pm 0.19$ & $0.80 \pm 0.06$ & $2.90 \pm 0.61$ & $0.95 \pm 0.14$ & 83\% \\
MACS1149 & 15 (126) & $3.52 \pm 0.37$ & $1.90 \pm 0.19$ & $2.19 \pm 0.20$ & $1.34 \pm 0.12$ & $4.92 \pm 0.65$ & $1.54 \pm 0.25$ & 100\% \\
\emph{El Gordo} & 14 (34) & $3.61 \pm 0.63$ & $0.70 \pm 0.41$ & $1.49 \pm 0.27$ & $0.27 \pm 0.19$ & $3.29 \pm 0.70$ & $0.00 \pm 0.49$ & 69\% \\
RMJ1212 & 13 (59) & $1.47 \pm 0.23$ & $0.82 \pm 0.12$ & $1.39 \pm 0.26$ & $0.65 \pm 0.12$ & $2.44 \pm 0.50$ & $0.60 \pm 0.19$ & 58\% \\
G165    & 17 (152) & $0.65 \pm 0.07$ & $0.43 \pm 0.04$ & $0.94 \pm 0.15$ & $0.38 \pm 0.06$ & $2.35 \pm 0.48$ & $0.48 \pm 0.15$ & 83\% \\
CLIO    & 9 (88) & $1.07 \pm 0.12$ & $0.61 \pm 0.09$ & $1.51 \pm 0.18$ & $0.63 \pm 0.11$ & $2.61 \pm 0.40$ & $0.14 \pm 0.20$ & 78\% \\
\hline
\end{tabular}
\end{table*}

\section{Results} \label{sec:Results}

Sections~\ref{sec:data}--\ref{sec:reconstruction} describe the analysis using A2744 as an example. The same procedure was applied to the other six PEARLS clusters: the source selection (with the catalogue differences given in Section~\ref{sec:data}), the shape measurement with the F200W calibration of Section~\ref{sec:calibration}, the inverse-variance weights, the Kaiser--Squires reconstruction, the uncertainty estimation and the mass estimation. Only the grid was chosen separately for each cluster, so that the cells contain enough galaxies (Section~\ref{sec:Source density and structure detection}). We first present the results for A2744 and then those for the other PEARLS clusters.

\subsection{Abell 2744}
\label{sec:A2744 results}

The reconstructed shear field of A2744 is shown in Figure~\ref{fig:A2744 shear field}. A clear tangential alignment pattern is observed around the cluster centre, consistent with the expected WL signal produced by a massive foreground lens. The signal extends across much of the observed field and traces several prominent mass concentrations visible in the cluster light distribution.

The convergence map reconstructed from this shear field is shown in Figure~\ref{fig:A2744 kappa}. The reconstruction reveals a complex mass distribution dominated by the central cluster core together with additional structures to the north and north-west. These coincide with the main core and the northern and north-western substructures of the UNCOVER strong-lensing model of \citet{Furtak_Zitrin_2023}, in which multiple images were identified around both substructures for the first time. The recovered morphology broadly follows the observed light distribution, despite the fact that no information regarding cluster-member galaxies was incorporated into the reconstruction procedure.

The high density of background galaxies available in the UNCOVER data allows the reconstruction to be performed at multiple resolutions. Using the fiducial $37\times32$ grid, the convergence map resolves three main mass concentrations. Increasing the resolution to $54\times47$ and $74\times64$ cells reveals additional substructure, although at the cost of increased statistical noise. The signal-to-noise analysis presented in Section~\ref{sec:Source density and structure detection} demonstrates that the northern mass concentration remains detectable across all tested resolutions, confirming that it is unlikely to be a noise fluctuation. The main peak, at the core of the cluster, is detected with an aperture signal-to-noise ratio of 32 above the typical level of the field. 

Using the mass-estimation procedure described in Section~\ref{sec:Mass estimation}, the 80 selected cells, which cover the core and the structures to the north and north-west, contain $M = (8.7 \pm 0.5)\times10^{14}\ M_\odot$ with the minimum of the convergence set to zero, and $(4.9 \pm 0.2)\times10^{14}\ M_\odot$ with the outer field set to zero. For comparison with previous works, we use the circle of 250\,kpc around the BCG, within which we obtain $M(<250\,{\rm kpc}) = (2.83 \pm 0.14)\times10^{14}\ M_\odot$ and $(1.87 \pm 0.06)\times10^{14}\ M_\odot$ for the two choices. 
Previous analyses within the same radius span a similar range. The JWST WL analysis of \citet{Harvey_2024} gives $(1.60^{+0.06}_{-0.09})\times10^{14}\ M_\odot$ for the core, and the WL-only reconstruction of  \citet{Patel2026} $(1.77 \pm 0.09)\times10^{14}\ M_\odot$, somewhat below (by 14 and 5 per cent) our value with the outer field set to zero. 
Strong-lensing and combined strong-lensing and WL analyses find $2.2$--$2.8\times10^{14}\ M_\odot$ \citep[e.g. $(2.76 \pm 0.08)\times10^{14}\ M_\odot$ and $(2.77 \pm 0.01)\times10^{14}\ M_\odot$;][]{Jauzac2015A2744, Jauzac_2016}, close to our value with the minimum set to zero. A cell-by-cell comparison with the convergence, shear and magnification of the UNCOVER strong-lensing model is given in Appendix~\ref{app:SL comparison}. The published masses therefore lie between, or slightly below, our two zero-point choices, and the uncertainty of the zero point dominates over the statistical uncertainty. Given the different datasets, reconstruction techniques, and assumptions adopted by these analyses, this level of agreement provides encouraging validation of the JEWELS WL reconstruction pipeline.

\begin{figure*}
    \centering
    \begin{subfigure}[t]{0.32\textwidth}
        \centering
        \includegraphics[width=\linewidth]{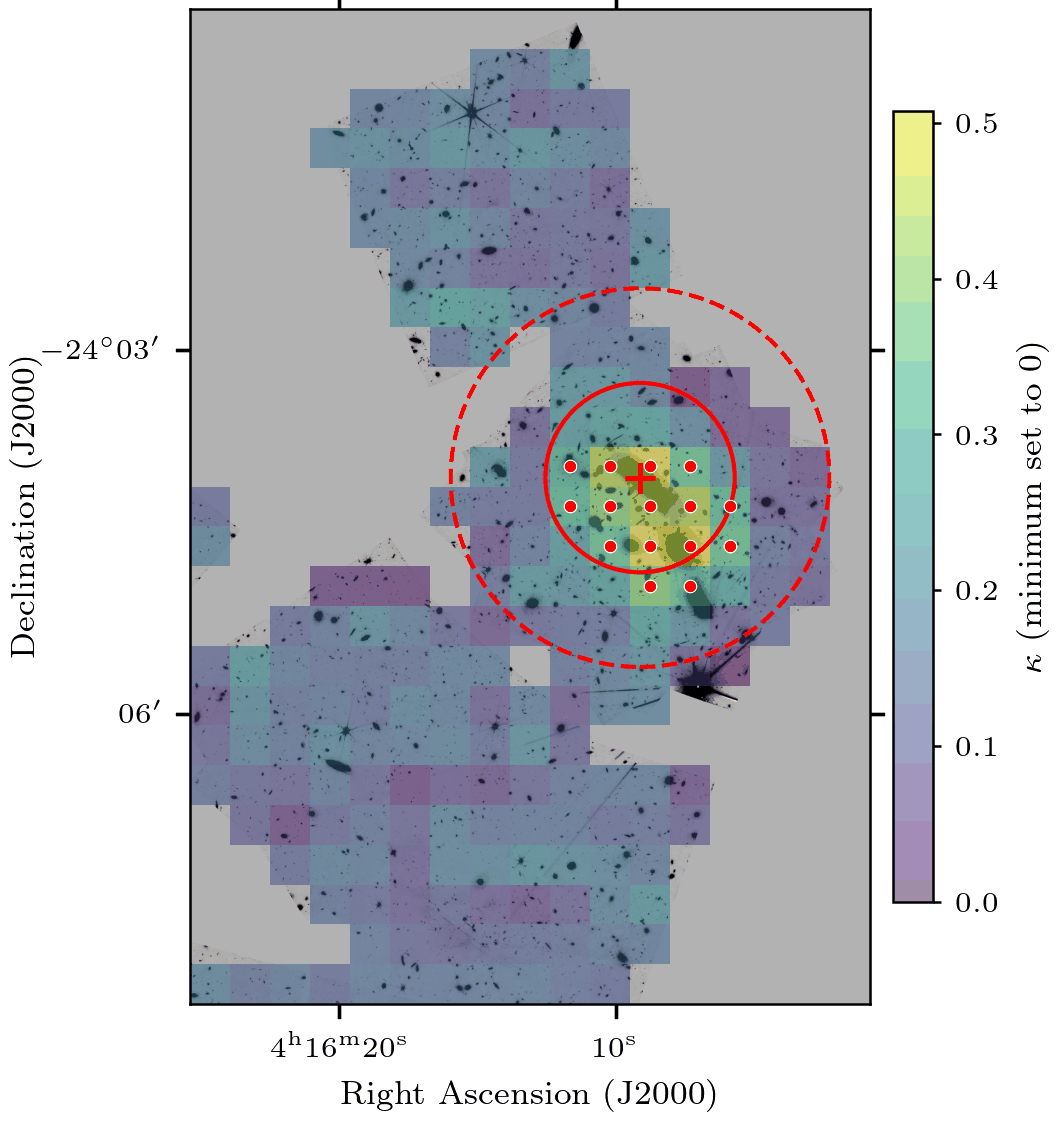}
        \caption{\small MACS0416}
        \label{fig:MACS0416 chosen mass cells}
    \end{subfigure}
    \hfill
    \begin{subfigure}[t]{0.32\textwidth}
        \centering
        \includegraphics[width=\linewidth]{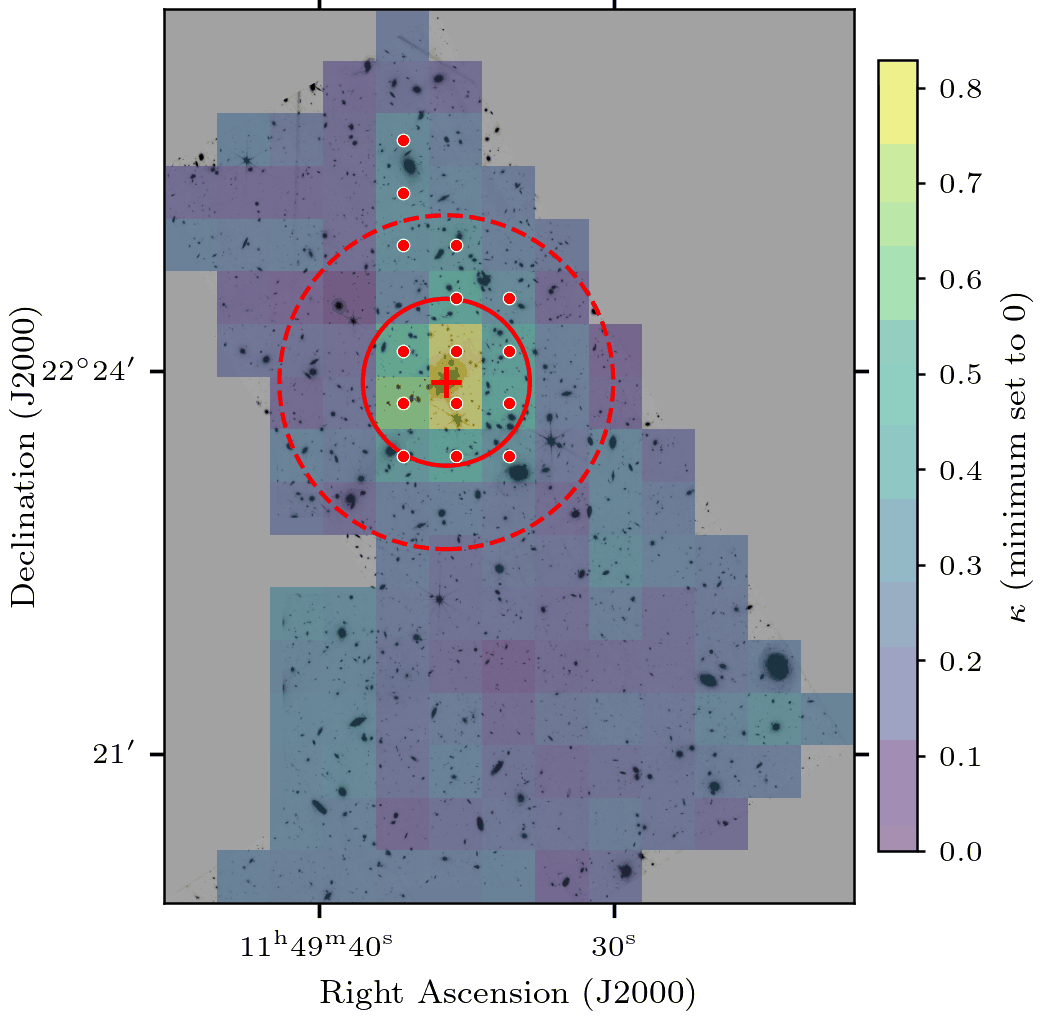}
        \caption{\small MACS1149}
        \label{fig:MACS1149 chosen mass cells}
    \end{subfigure}
    \hfill
    \begin{subfigure}[t]{0.32\textwidth}
        \centering
        \includegraphics[width=\linewidth]{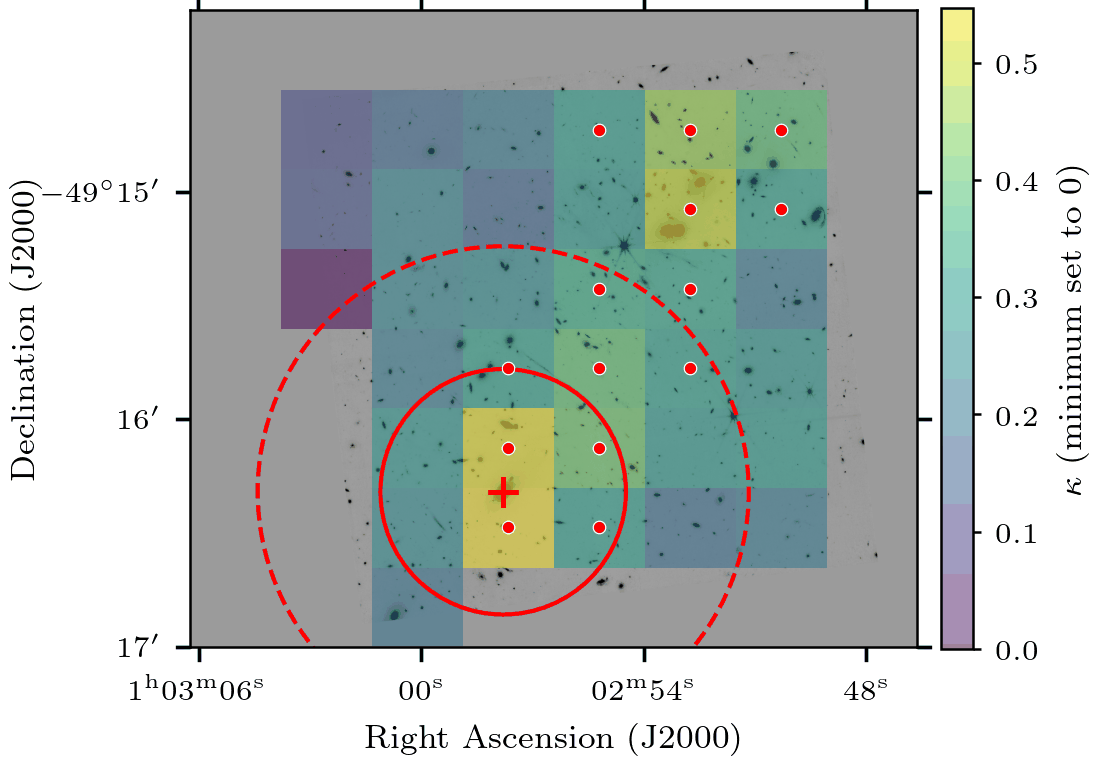}
        \caption{\small \emph{El Gordo}}
        \label{fig:ElGordo chosen mass cells}
    \end{subfigure}

    \vspace{1em} % space between rows

    \begin{subfigure}[t]{0.32\textwidth}
        \centering
        \includegraphics[width=\linewidth]{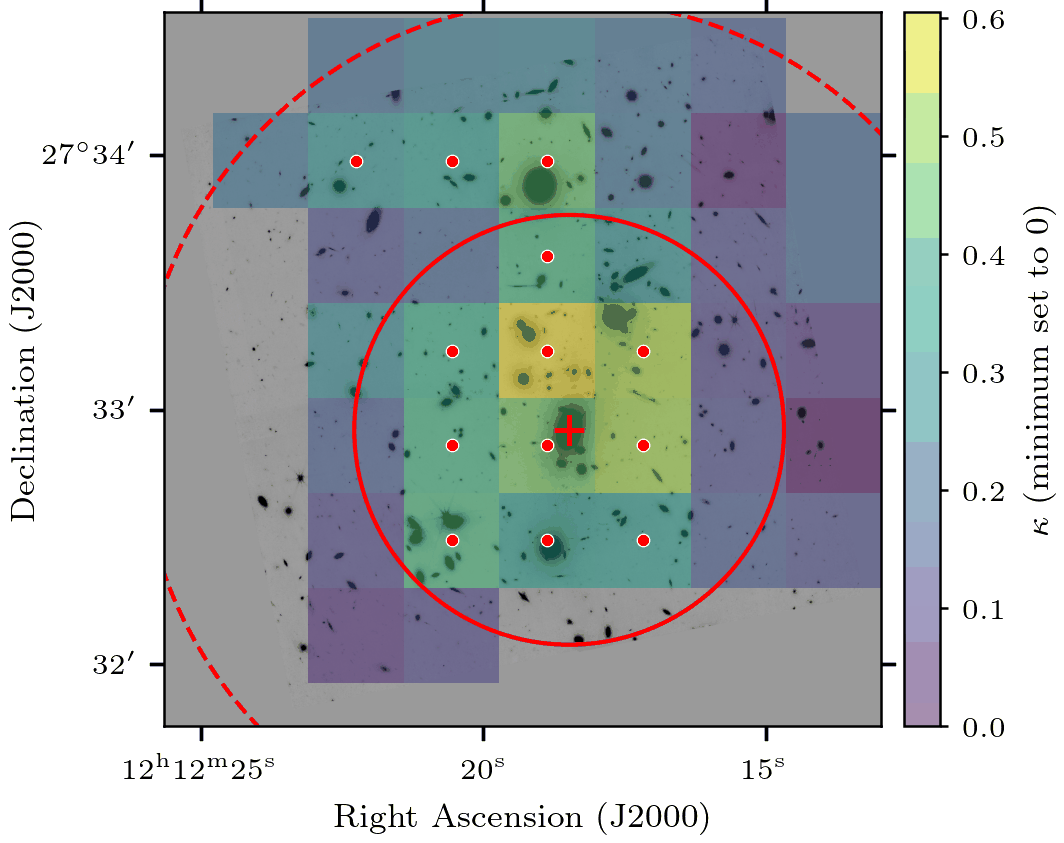}
        \caption{\small RMJ1212}
        \label{fig:rmj1212 chosen mass cells}
    \end{subfigure}
    \hfill
    \begin{subfigure}[t]{0.32\textwidth}
        \centering
        \includegraphics[width=\linewidth]{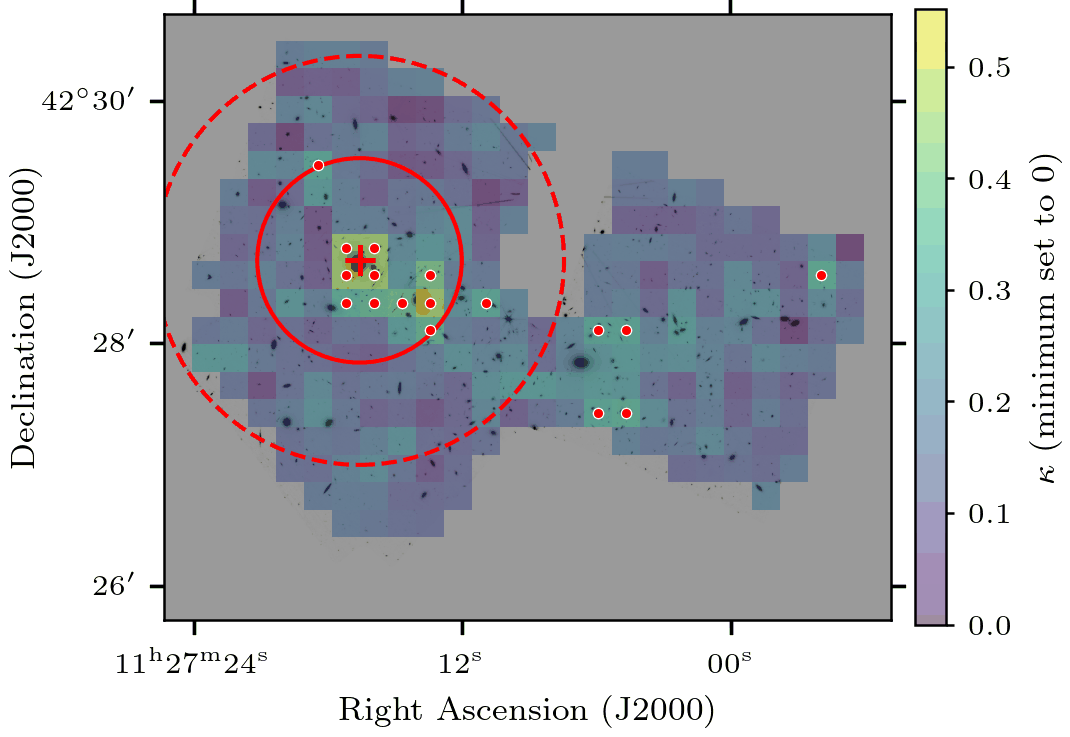}
        \caption{\small G165}
        \label{fig:G165 chosen mass cells}
    \end{subfigure}
    \hfill
    \begin{subfigure}[t]{0.32\textwidth}
        \centering
        \includegraphics[width=\linewidth]{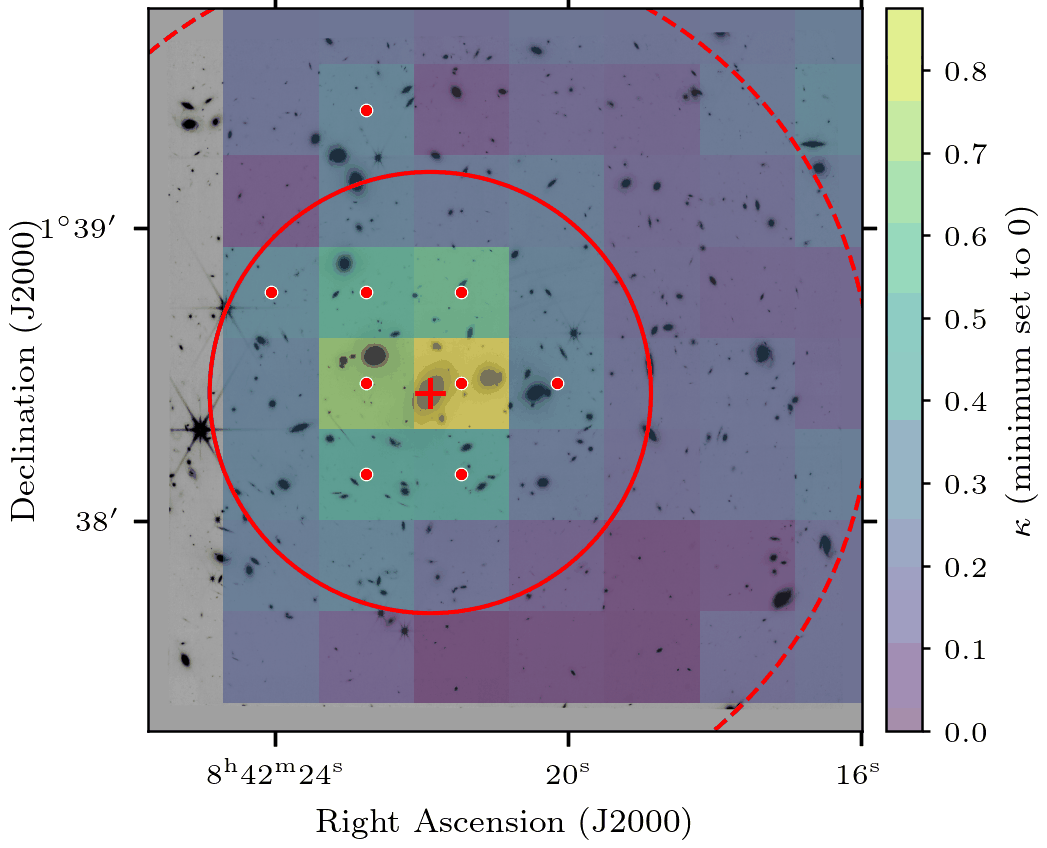}
        \caption{\small CLIO}
        \label{fig:CLIO chosen mass cells}
    \end{subfigure}
    \caption{\small The same as Figure~\ref{fig:A2744 chosen mass cells}, for the six PEARLS clusters. The convergence maps (minimum set to zero) are shown on top of the images, with the cells selected for the mass estimation ($\kappa > 0.30$) in red and the circles of radius 250\,kpc (solid) and 500\,kpc (dashed) around the BCG (cross). For RMJ1212 and CLIO, the NIRCam module containing the cluster is shown. For elaboration, see Section~\ref{sec:Mass estimation}.}
    \label{fig:chosen mass cells}
\end{figure*}

\subsection{MACS0416}
\label{sec:MACS0416 results}

\begin{figure*}
    \centering
    \includegraphics[width=\textwidth]{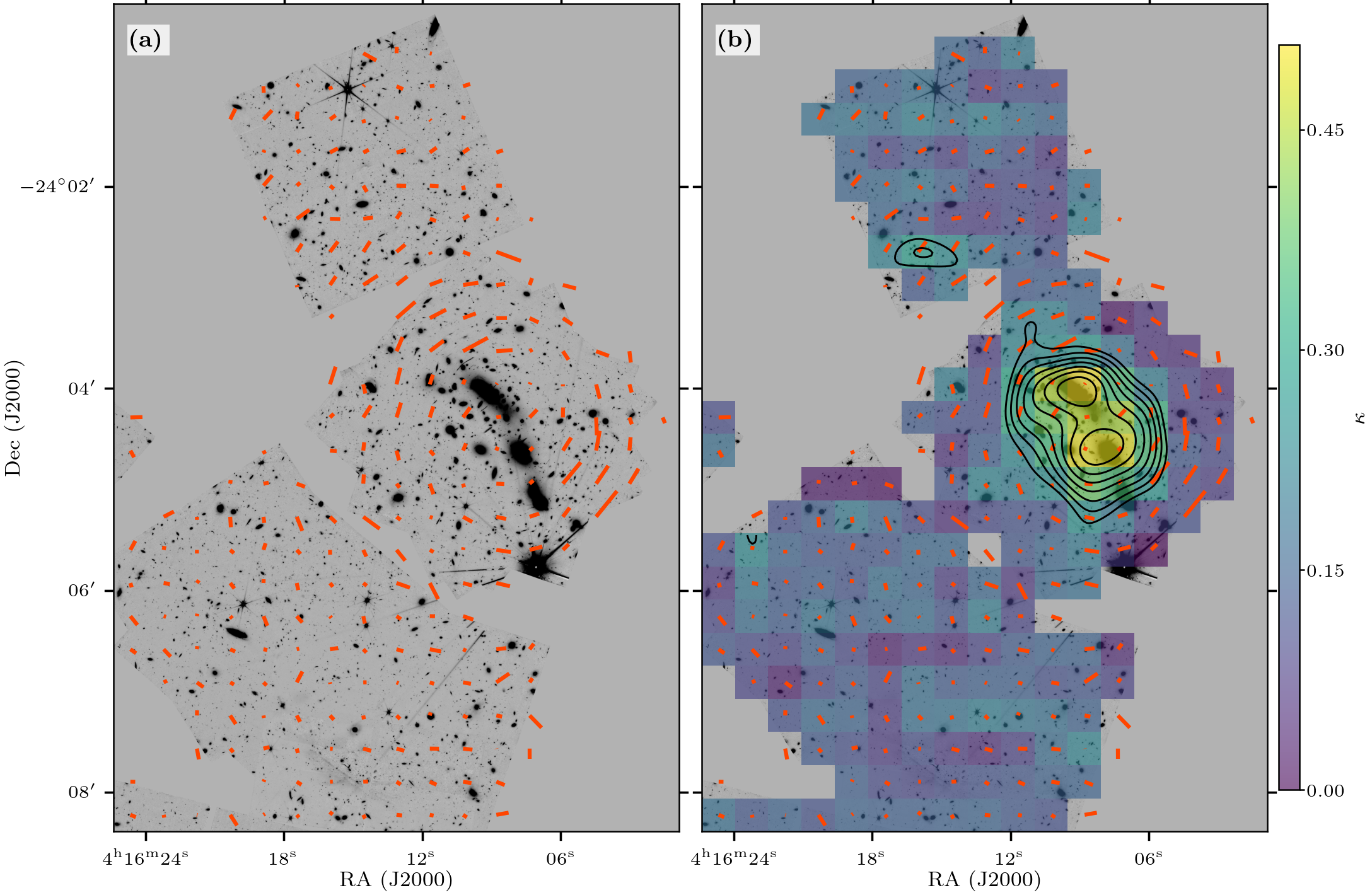}
    \caption{\small The WL reconstruction of MACS0416. (a) The average shear field (orange): the length of each line is proportional to the shear's strength $\langle g \rangle_{ij}$ and its angle matches $\langle \phi \rangle_{ij}$ in the corresponding grid cell. (b) The convergence map with its contours (black) and the shear lines overplotted. The minimum of $\kappa$ is set to zero; the contour levels are as in Figure~\ref{fig:A2744 kappa}. A cell with $\kappa=1$ contains $2.3\times10^{13}\,M_\odot$ ($\Sigma_c\mathcal{J}$). The part of the mosaic used for the analysis is shown: the cluster pointing, the NIRCam module north of it and the field to the south-west.}
    \label{fig:MACS0416 maps}
\end{figure*}

The reconstructed shear field of MACS0416 is shown in Figure~\ref{fig:MACS0416 maps}a. A clear tangential alignment pattern is seen around the cluster core, while the northern module and the south-western field show no comparable coherent pattern.

The corresponding convergence map is presented in Figure~\ref{fig:MACS0416 maps}b. The reconstruction reveals a single mass concentration, elongated from north-east to south-west along the line connecting the two BCGs, with its highest convergence ($\kappa\approx0.5$) on the north-eastern and the south-western BCG. This elongated, bimodal structure is the one known from strong-lensing analyses \citep[e.g.][]{Zitrin2013M0416, Jauzac2014M0416, Diego2024M0416}. The northern module and the south-western field show only weak structures ($\kappa\lesssim0.25$). As for the other clusters, no information on cluster-member galaxies was used in the reconstruction.
MACS0416 has the highest density of background galaxies among the PEARLS clusters in our sample. We adopt a $17\times25$ grid, with cells of $19.8''\times19.7''$ ($106\times105$\,kpc) and on average 33 galaxies per cell; all cells within the field contain at least eight galaxies. The median bootstrap uncertainty of a cell is $\sigma_\kappa = 0.042$, and the scatter of the B-mode map is 0.048 (Section~\ref{sec:Error estimation}). The signal-to-noise map, with an aperture radius of $30''$, is shown in Figure~\ref{fig:signal to noise}; the main peak is detected with an aperture signal-to-noise ratio of 17.9.

Applying the mass-estimation procedure described in Section~\ref{sec:Mass estimation}, the 15 selected cells, all around the two BCGs, contain $M = (1.40 \pm 0.16)\times10^{14}\ M_\odot$ with the minimum of the convergence set to zero, and $(0.90 \pm 0.06)\times10^{14}\ M_\odot$ with the outer field set to zero (Figure~\ref{fig:chosen mass cells}). Within 250\,kpc of the north-eastern BCG we obtain $M(<250\,{\rm kpc}) = (1.39 \pm 0.19)\times10^{14}\ M_\odot$ and $(0.80 \pm 0.06)\times10^{14}\ M_\odot$, respectively, and within 500\,kpc (83 per cent of the circle within the field) $(2.90 \pm 0.61)\times10^{14}\ M_\odot$ and $(0.95 \pm 0.14)\times10^{14}\ M_\odot$.
Lens models of MACS0416 give larger masses. The analysis closest to ours is that of \citet{Gonzalez2020M0416}, which combines HST weak lensing with the strong-lensing model of \citet{Jauzac2014M0416} and is centred on the same (north-eastern) BCG: they find $(2.71\pm0.12)\times10^{14}\ M_\odot$ within 250\,kpc, about twice our value with the minimum of the convergence set to zero. Strong-lensing models give $1.6$--$1.7\times10^{14}\ M_\odot$ already within 200\,kpc: \citet{Jauzac2014M0416} find $(1.60\pm0.01)\times10^{14}\ M_\odot$, and \citet{Diego2024M0416}, using the same JWST imaging as ours, find $1.72\times10^{14}\ M_\odot$ within 200\,kpc of the north-eastern BCG and $3.81\times10^{14}\ M_\odot$ within 400\,kpc, a circle that contains both mass components. The combined strong- and weak-lensing analysis of \citet{Jauzac2015M0416} gives a similar $(4.12\pm0.17)\times10^{14}\ M_\odot$ within 400\,kpc of a point between the two BCGs. Both values are above our mass within 500\,kpc.
Our masses are therefore well below those of the lens models. Within 250\,kpc, our value with the minimum of the convergence set to zero is half that of \citet{Gonzalez2020M0416} (a difference of 5.9$\sigma$), and it is 13--19 per cent below the strong-lensing masses within the smaller radius of 200\,kpc. Within 500\,kpc, our value is 24 and 30 per cent below the masses within 400\,kpc of \citet{Diego2024M0416} and \citet{Jauzac2015M0416}, respectively (1.5 and 1.9$\sigma$), although 17 per cent of our circle lies outside the field. This differs from A2744 and MACS1149, where the strong lens-model masses are close to, or at most 30 per cent above, our upper value.

\subsection{MACS1149}
\label{sec:MACS1149 results}

\begin{figure*}
    \centering
    \includegraphics[width=\textwidth]{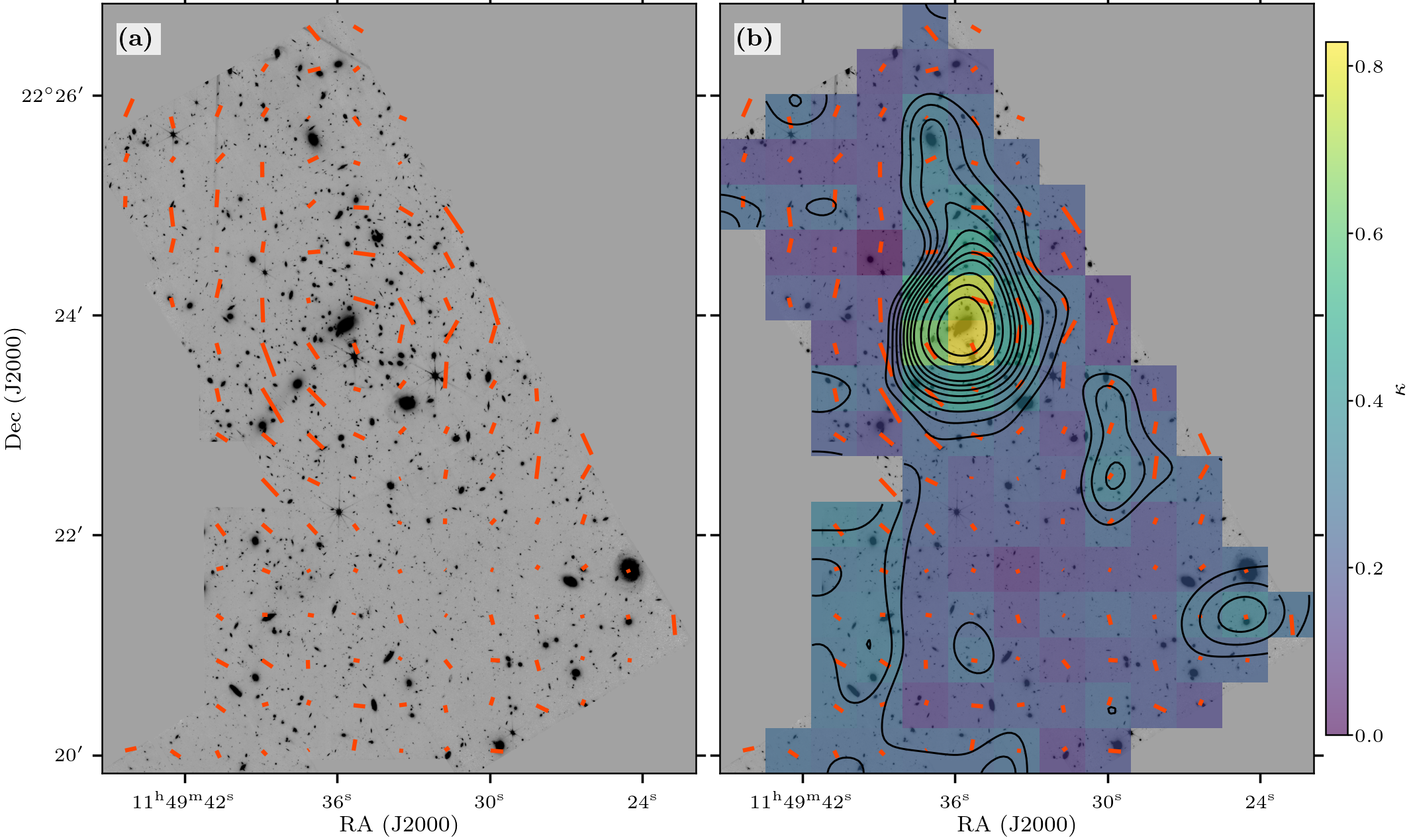}
    \caption{\small The WL reconstruction of MACS1149. (a) The average shear field (orange): the length of each line is proportional to the shear's strength $\langle g \rangle_{ij}$ and its angle matches $\langle \phi \rangle_{ij}$ in the corresponding grid cell. (b) The convergence map with its contours (black) and the shear lines overplotted. The minimum of $\kappa$ is set to zero and the contour levels are as in Figure~\ref{fig:A2744 kappa}. A cell with $\kappa=1$ contains $5.1\times10^{13}\,M_\odot$ ($\Sigma_c\mathcal{J}$). The contiguous central part of the mosaic, used for the analysis, is shown.}
    \label{fig:MACS1149 maps}
\end{figure*}

The reconstructed shear field of MACS1149 is shown in Figure~\ref{fig:MACS1149 maps}a. A coherent tangential alignment pattern is visible around the BCG.

The corresponding convergence map is presented in Figure~\ref{fig:MACS1149 maps}b. The reconstruction shows one strong, compact peak ($\kappa\approx0.85$ with the minimum set to zero), centred on the BCG and extending to the north, while the rest of the field shows only weak structures ($\kappa\lesssim0.3$). This agrees with the regular, BCG-centred mass distribution of strong-lensing models of the cluster core \citep[e.g.][]{Zitrin_Broadhurst_2009, Treu2016Refsdal}.

We adopt a $13\times17$ grid, with cells of $24.9''\times24.7''$ ($159\times158$\,kpc) and on average 32 galaxies per cell; all cells within the field contain at least eight galaxies. The median bootstrap uncertainty of a cell is $\sigma_\kappa = 0.047$, and the scatter of the B-mode map is 0.070 (Section~\ref{sec:Error estimation}). The signal-to-noise map, with an aperture radius of $37''$, is shown in Figure~\ref{fig:signal to noise}; the main peak is detected with an aperture signal-to-noise ratio of $16.9$.

Applying the mass-estimation procedure described in Section~\ref{sec:Mass estimation}, the 15 selected cells around the BCG and the structure north of it contain $M = (3.52 \pm 0.37)\times10^{14}\ M_\odot$ with the minimum of the convergence set to zero, and $(1.90 \pm 0.19)\times10^{14}\ M_\odot$ with the outer field set to zero (Figure~\ref{fig:chosen mass cells}); five isolated cells 0.7--1.4\,Mpc south of the BCG are not included. Within 250\,kpc of the BCG we obtain $M(<250\,{\rm kpc}) = (2.19 \pm 0.20)\times10^{14}\ M_\odot$ and $(1.34 \pm 0.12)\times10^{14}\ M_\odot$, respectively, and within 500\,kpc (fully within the field) $(4.92 \pm 0.65)\times10^{14}\ M_\odot$ and $(1.54 \pm 0.25)\times10^{14}\ M_\odot$. At the redshift of MACS1149, the field extends only to $\sim$1.3\,Mpc from the BCG, so the outer field still contains cluster mass ($\kappa\approx0.2$ with the minimum set to zero), and the values with the outer field set to zero are strong underestimates: the mass between 300 and 500\,kpc almost vanishes with this choice.
These masses can be compared with lens models of the cluster core, which, like ours, are centered on the BCG. The strong-lensing model of \citet{Grillo2016Refsdal}, based on HST data, gives $(5.9\pm0.1)\times10^{14}\ M_\odot$ within 500\,kpc, about 20 per cent above our value with the minimum of the convergence set to zero (a difference of 1.5$\sigma$). At smaller radii, the projected mass within $40''$ (about 255\,kpc) derived by \citet{Umetsu2016CLASH} from the HST strong- and weak-lensing model of \citet{Zitrin_2015}, $(2.8\pm0.5)\times10^{14}\ M_\odot$, is about 30 per cent above our value within 250\,kpc (1.1$\sigma$), and the recent strong-lensing model based on JWST imaging from the VENUS survey gives $1.78\times10^{14}\ M_\odot$ within 200\,kpc \citep[with an uncertainty of about 30 per cent;][]{Allingham2026VENUS}, between our two values at the slightly larger radius of 250\,kpc. As for A2744, the lens-model masses are therefore close to, or somewhat above, our upper value. This is expected, since in the field of MACS1149 the minimum of the convergence still lies within the cluster, so that even the upper value misses part of the mass, and since our cells of $25''$ smooth the core.

\subsection{\emph{El Gordo}}
\label{sec:ElGordo results}

\begin{figure*}
    \centering
    \includegraphics[width=\textwidth]{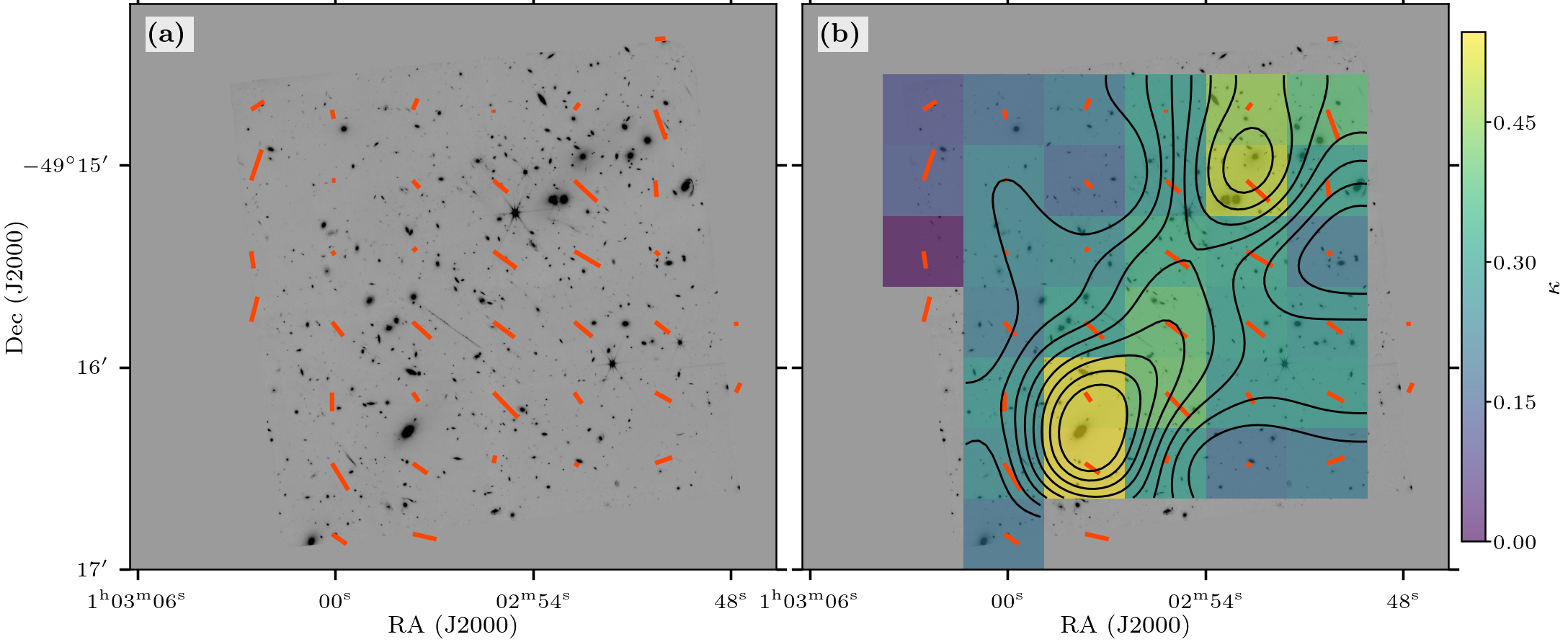}
    \caption{\small The WL reconstruction of \emph{El Gordo}. (a) The average shear field (orange): the length of each line is proportional to the shear's strength $\langle g \rangle_{ij}$ and its angle matches $\langle \phi \rangle_{ij}$ in the corresponding grid cell. (b) The convergence map with its contours (black) and the shear lines overplotted. The minimum of $\kappa$ is set to zero and the contour levels are as in Figure~\ref{fig:A2744 kappa}. A cell with $\kappa=1$ contains $6.6\times10^{13}\,M_\odot$ ($\Sigma_c\mathcal{J}$).}
    \label{fig:ElGordo maps}
\end{figure*}

\emph{El Gordo} is the highest-redshift cluster in our sample ($z=0.87$). The PEARLS F200W field covers only about one NIRCam module around the cluster ($\sim3.2'\times2.8'$, about $1.5\times1.3$\,Mpc), and only 714 background galaxies ($1<z<5$) are available, since fewer galaxies lie behind the cluster and they are fainter and smaller. The reconstructed shear field is shown in Figure~\ref{fig:ElGordo maps}a.

The corresponding convergence map is presented in Figure~\ref{fig:ElGordo maps}b. Despite the small number of galaxies, the reconstruction clearly shows the two subclusters of the merger. The south-eastern peak lies on the BCG and the north-western peak on the north-western group of bright galaxies; their convergences are similar ($\kappa = 0.55\pm0.06$ and $0.50\pm0.06$, with the minimum set to zero) and a ridge of lower convergence ($\kappa\approx0.3$--0.4) connects them. The bimodal structure agrees with previous WL \citep{Jee2014ElGordo, Kim2021ElGordo} and strong-lensing analyses \citep{Zitrin2013ElGordo, Diego2023ElGordo, Frye2023ElGordo}; the similar peak heights are consistent with the nearly equal masses of the two cores in the strong-lensing models \citep{Diego2023ElGordo, Frye2023ElGordo}, while the WL analyses, which extend to larger radii, find the north-western subcluster more massive by a factor of 1.5--2 \citep{Jee2014ElGordo, Kim2021ElGordo}.

We adopt a coarse $8\times8$ grid, with cells of $24.0''\times21.0''$ ($185\times162$\,kpc) and on average 21 galaxies per cell; all cells within the field contain at least eight galaxies. The median bootstrap uncertainty of a cell is $\sigma_\kappa = 0.058$, and the scatter of the B-mode map is 0.086 (Section~\ref{sec:Error estimation}). The signal-to-noise map, with an aperture radius of $36''$, is shown in Figure~\ref{fig:signal to noise}; the main peak is detected with an aperture signal-to-noise ratio of 7.0.

Applying the mass-estimation procedure described in Section~\ref{sec:Mass estimation}, the 14 selected cells, which cover both subclusters, contain $M = (3.61 \pm 0.63)\times10^{14}\ M_\odot$ with the minimum of the convergence set to zero (Figure~\ref{fig:chosen mass cells}). Within 250 and 500\,kpc of the south-eastern BCG (89 and 69 per cent of the circles within the field) we obtain $(1.49 \pm 0.27)\times10^{14}\ M_\odot$ and $(3.29 \pm 0.70)\times10^{14}\ M_\odot$, respectively. The cluster fills most of the field, so the outer field (beyond 800\,kpc, only the corners of the field) still contains cluster mass ($\kappa\approx0.3$ with the minimum set to zero), and the values with the outer field set to zero (Table~\ref{tab:masses}) are strong underestimates: within 500\,kpc, this choice leaves no mass at all.

The strong-lensing model of \citet{Cerny2018RELICS}, based on HST data from RELICS and centered on the same BCG, gives $(11.0\pm0.7)\times10^{14}\ M_\odot$ within 500\,kpc, about three times our value with the minimum of the convergence set to zero, for which only 69 per cent of the circle lies within our field. The models based on the PEARLS JWST imaging give the mass within 500\,kpc of a point near the middle of the two subclusters, a circle that contains both: $(7.0\pm0.3)\times10^{14}\ M_\odot$ \citep{Frye2023ElGordo} and $8.0$--$8.6\times10^{14}\ M_\odot$ \citep{Diego2023ElGordo}. Around the same point (the galaxy adopted as the centre by \citealt{Diego2023ElGordo}), 98 per cent of the 500\,kpc circle lies within our field, and we obtain $(5.3\pm1.1)\times10^{14}\ M_\odot$ with the minimum of the convergence set to zero, 25 and 34--38 per cent below these values (1.5 and 2.5--3$\sigma$, respectively). As for MACS1149, the strong-lensing masses are therefore somewhat above our upper value, as expected since the minimum of the convergence in this small field still lies within the cluster.

\subsection{RMJ1212}
\label{sec:RMJ1212 results}

\begin{figure*}
    \centering
    \includegraphics[width=\textwidth]{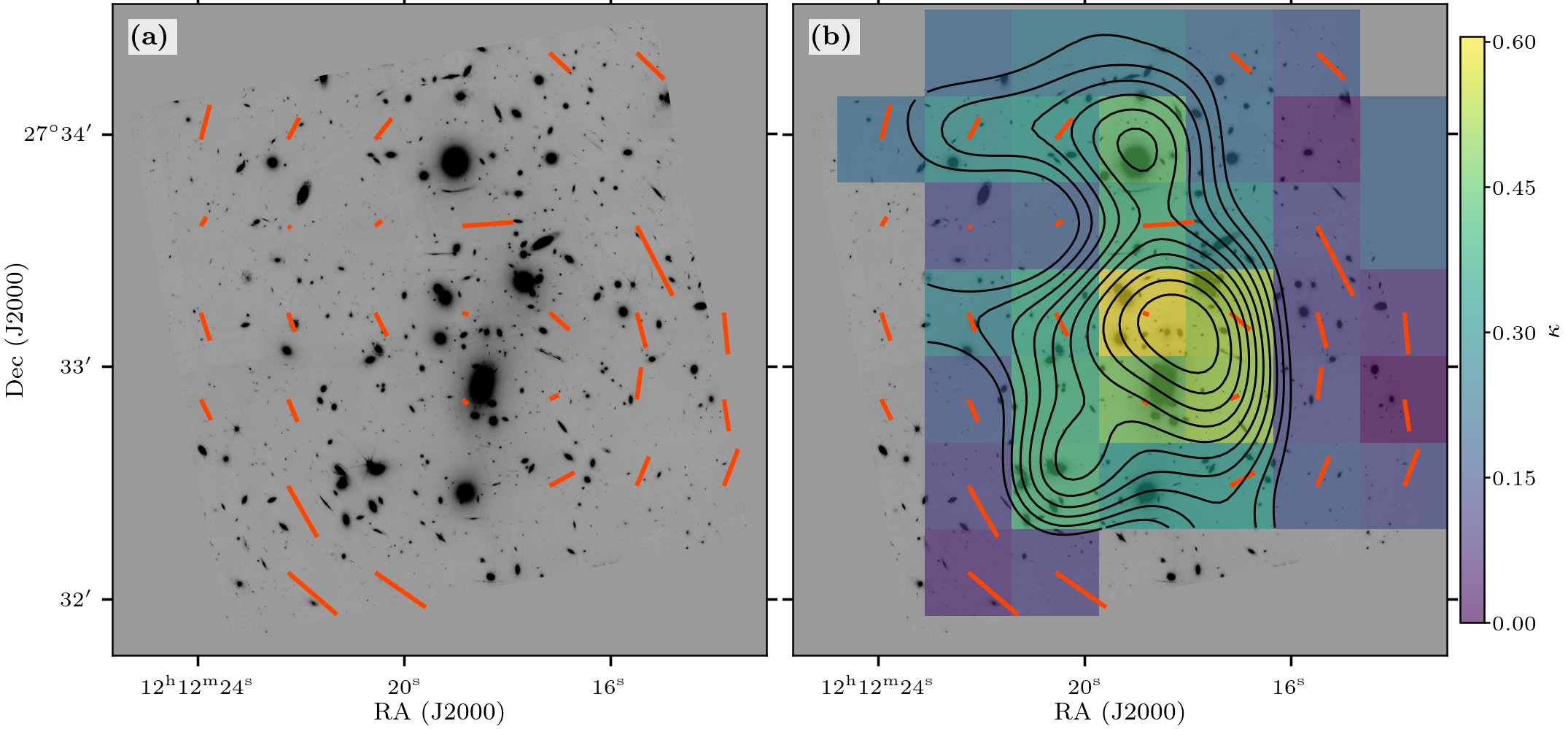}
    \caption{\small The WL reconstruction of RMJ1212. (a) The average shear field (orange): the length of each line is proportional to the shear's strength $\langle g \rangle_{ij}$ and its angle matches $\langle \phi \rangle_{ij}$ in the corresponding grid cell. (b) The convergence map with its contours (black) and the shear lines overplotted. The minimum of $\kappa$ is set to zero and the contour levels are as in Figure~\ref{fig:A2744 kappa}. A cell with $\kappa=1$ contains $2.7\times10^{13}\,M_\odot$ ($\Sigma_c\mathcal{J}$). The NIRCam module containing the cluster is shown.}
    \label{fig:rmj1212 maps}
\end{figure*}

The reconstructed shear field of RMJ1212 is shown in Figure~\ref{fig:rmj1212 maps}a. Despite the substantially smaller number of background galaxies available for analysis compared to A2744, the shear map exhibits a clear tangential alignment pattern around the cluster centre, as expected. The detected WL signal traces the main luminous structures of the cluster and demonstrates that the reconstruction remains viable even in a relatively sparse-source regime.

The corresponding convergence map is presented in Figure~\ref{fig:rmj1212 maps}b. The reconstruction reveals a dominant central mass concentration, elongated along the north--south chain of bright cluster galaxies. 
\citet{Rines_2022} find that three of the four brightest galaxies of the cluster, which lie along this chain, have line-of-sight velocities that differ by more than 1000\,km\,s$^{-1}$ from the cluster mean, which they consider indicative of substructure in an unrelaxed cluster. The elongated mass distribution we recover is consistent with this picture.
We highlight again that, as in the case of A2744, the recovered mass map was obtained without incorporating any information regarding cluster-member galaxies or their luminosities.

The lower source density of RMJ1212 results in a noisier reconstruction than that obtained for A2744. We adopt a $12\times18$ grid, with cells of $22.5''\times22.3''$ ($111\times110$\,kpc) and on average 17 galaxies per cell. Background galaxies are scarce in the core, where the bright cluster members cover a large part of the image, and 4 of the 10 cells of the core contain fewer than eight galaxies; a coarser grid would keep all of them but blur the elongated structure. The median bootstrap uncertainty of a cell is $\sigma_\kappa = 0.056$, and the scatter of the B-mode map is 0.078 (Section~\ref{sec:Error estimation}). The signal-to-noise map, with an aperture radius of $34''$ (1.5 cell sides), is shown in Figure~\ref{fig:signal to noise}; the main peak is detected with an aperture signal-to-noise ratio of 13.0.

It lies in the cell that contains the BCG, while the highest convergence is in the cell just north of it (Figure~\ref{fig:rmj1212 maps}b), between the BCG and the prominent elliptical galaxy $\sim$60$''$ to the north, consistent with a mass distribution elongated along the chain of bright galaxies; at this resolution, the position of the peak is determined to about one cell.

Applying the mass-estimation procedure described in Section~\ref{sec:Mass estimation}, the 13 selected cells, mainly along the north--south structure, contain $M = (1.47 \pm 0.23)\times10^{14}\ M_\odot$ with the minimum of the convergence set to zero, and $(0.82 \pm 0.12)\times10^{14}\ M_\odot$ with the outer field set to zero. Within 250\,kpc of the BCG we obtain $M(<250\,{\rm kpc}) = (1.39 \pm 0.26)\times10^{14}\ M_\odot$ and $(0.65 \pm 0.12)\times10^{14}\ M_\odot$, respectively (94 per cent of the circle lies within the field of view). Direct comparisons with previous studies are limited because most published mass estimates for RMJ1212 refer to $M_{200}$ or $M_{500}$ measurements on substantially larger physical scales than those probed by the present reconstruction. A more appropriate comparison is provided by the strong-lensing analysis of \citet{Zitrin_2020}, who found an effective Einstein radius of $31.6''$ (about 160\,kpc, for $z_s = 2$) and a mass of $(1.53 \pm 0.31)\times10^{14}\ M_\odot$ within the critical curves. This is slightly larger than our mass within the larger radius of 250\,kpc, even with the minimum of the convergence set to zero, although the difference is within the uncertainties. Since the mass within 250\,kpc should be at least that within the Einstein radius, our reconstruction probably underestimates the mass of the strong-lensing core. This is expected: our cells of $22''$ are comparable to the Einstein radius and smooth the core, which also contains few background galaxies (see above).

\subsection{PLCK G165.7+67.0}
\label{sec:G165 results}

\begin{figure*}
    \centering
    \includegraphics[width=\textwidth]{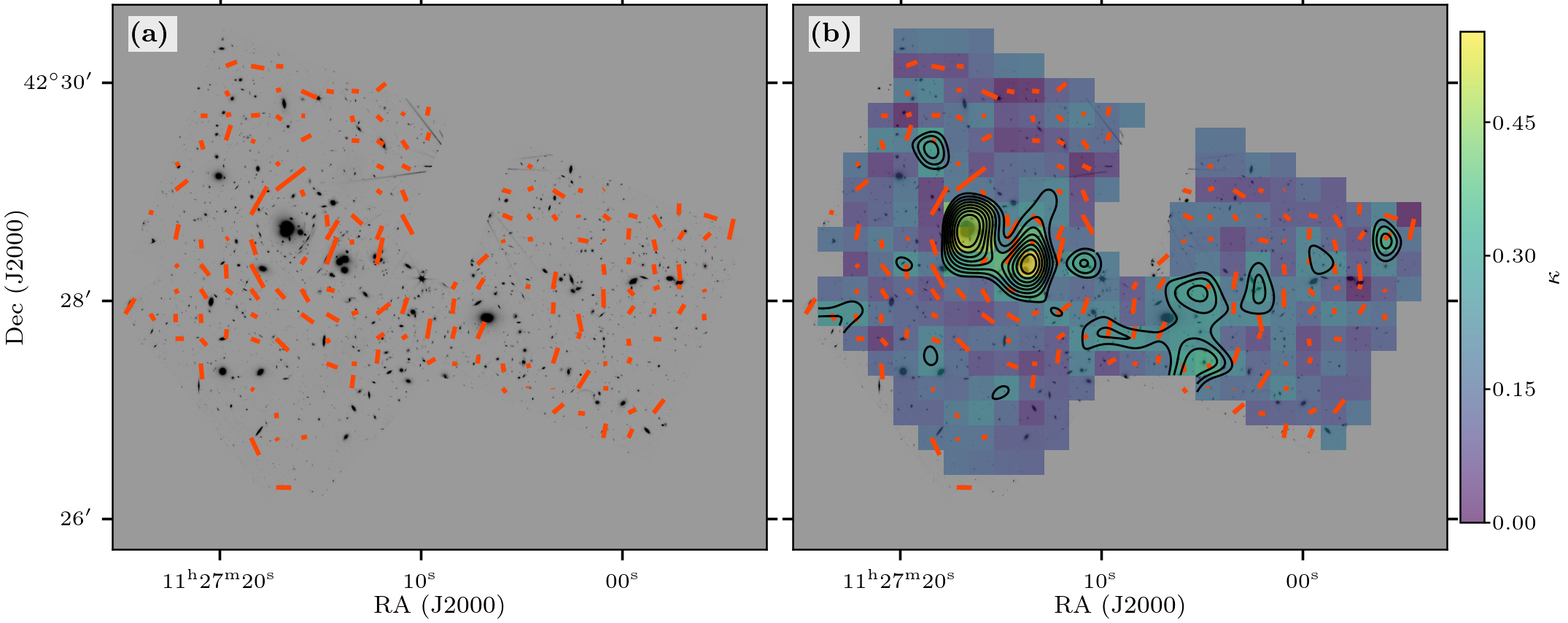}
    \caption{\small The WL reconstruction of G165. (a) The average shear field (orange): the length of each line is proportional to the shear's strength $\langle g \rangle_{ij}$ and its angle matches $\langle \phi \rangle_{ij}$ in the corresponding grid cell. (b) The convergence map with its contours (black) and the shear lines overplotted. The minimum of $\kappa$ is set to zero and the contour levels are as in Figure~\ref{fig:A2744 kappa}. A cell with $\kappa=1$ contains $1.0\times10^{13}\,M_\odot$ ($\Sigma_c\mathcal{J}$).}
    \label{fig:G165 maps}
\end{figure*}

The reconstructed shear field of G165 is shown in Figure~\ref{fig:G165 maps}a. A coherent tangential alignment pattern is visible across the field, indicating the presence of a significant WL signal. Although the source density is lower than that of A2744, the measured shear field remains sufficiently robust to trace the dominant mass structures of the cluster.

The corresponding convergence map is presented in Figure~\ref{fig:G165 maps}b. The two strongest mass concentrations lie in the north-eastern part of the field and correspond to the two components of this binary cluster \citep{Frye_2019, Pascale_2022}: one on the BCG, in the north-eastern component, and one about $40''$ to its south-west, on the bright galaxies of the south-western component (the two cores are $38''$ apart; \citealt{Frye_2024}). The second NIRCam module, further to the south-west, shows only weaker peaks ($\kappa \approx 0.3$). The recovered mass peaks are spatially associated with the principal concentrations of cluster light, despite the fact that no information regarding cluster-member galaxies was included in the reconstruction.

As for RMJ1212, the lower source density available in G165 results in a noisier convergence map than that obtained for A2744. We adopt a $26\times22$ grid, with cells of $13.8''\times13.6''$ ($68\times67$\,kpc) and on average 9 galaxies per cell. With a coarser grid ($18\times15$, cells of $20''$) the two central mass concentrations merge into one; the finer grid separates them, at the price that 42 per cent of the cells contain fewer than eight galaxies and that individual cells are dominated by noise.  The median bootstrap uncertainty of a cell is $\sigma_\kappa = 0.063$, and the scatter of the B-mode map is 0.069 (Section~\ref{sec:Error estimation}). The signal-to-noise map, with an aperture radius of $21''$, is shown in Figure~\ref{fig:signal to noise}; the main peak is detected with an aperture signal-to-noise ratio of 9.5.

Applying the mass-estimation procedure described in Section~\ref{sec:Mass estimation}, the 17 selected cells, which include the two central concentrations and several smaller ones, contain $M = (0.65 \pm 0.07)\times10^{14}\ M_\odot$ with the minimum of the convergence set to zero, and $(0.43 \pm 0.04)\times10^{14}\ M_\odot$ with the outer field set to zero. Within 250\,kpc of the BCG we obtain $M(<250\,{\rm kpc}) = (0.94 \pm 0.15)\times10^{14}\ M_\odot$ and $(0.38 \pm 0.06)\times10^{14}\ M_\odot$, respectively. These results can be compared with previous lensing analyses of the cluster. \citet{Frye_2024} find a projected mass of $(2.6 \pm 0.3)\times10^{14}\ M_\odot$ within 600\,kpc of the luminosity-weighted centre of the cluster, consistent with the earlier estimate of \citet{Pascale_2022}, $(2.36 \pm 0.23)\times10^{14}\ M_\odot$. These masses refer to a larger radius and a different centre than ours, and a circle of 600\,kpc extends well beyond our field of view. At our largest radius, 500\,kpc (83 per cent of the circle within the field), we obtain $(2.35 \pm 0.48)\times10^{14}\ M_\odot$ with the minimum of the convergence set to zero, close to the strong-lensing values at the somewhat larger radius, and $(0.48 \pm 0.15)\times10^{14}\ M_\odot$ with the outer field set to zero. The latter is much lower, since at this radius the outer field still contains cluster mass.

\subsection{CLIO}
\label{sec:CLIO results}

\begin{figure*}
    \centering
    \includegraphics[width=\textwidth]{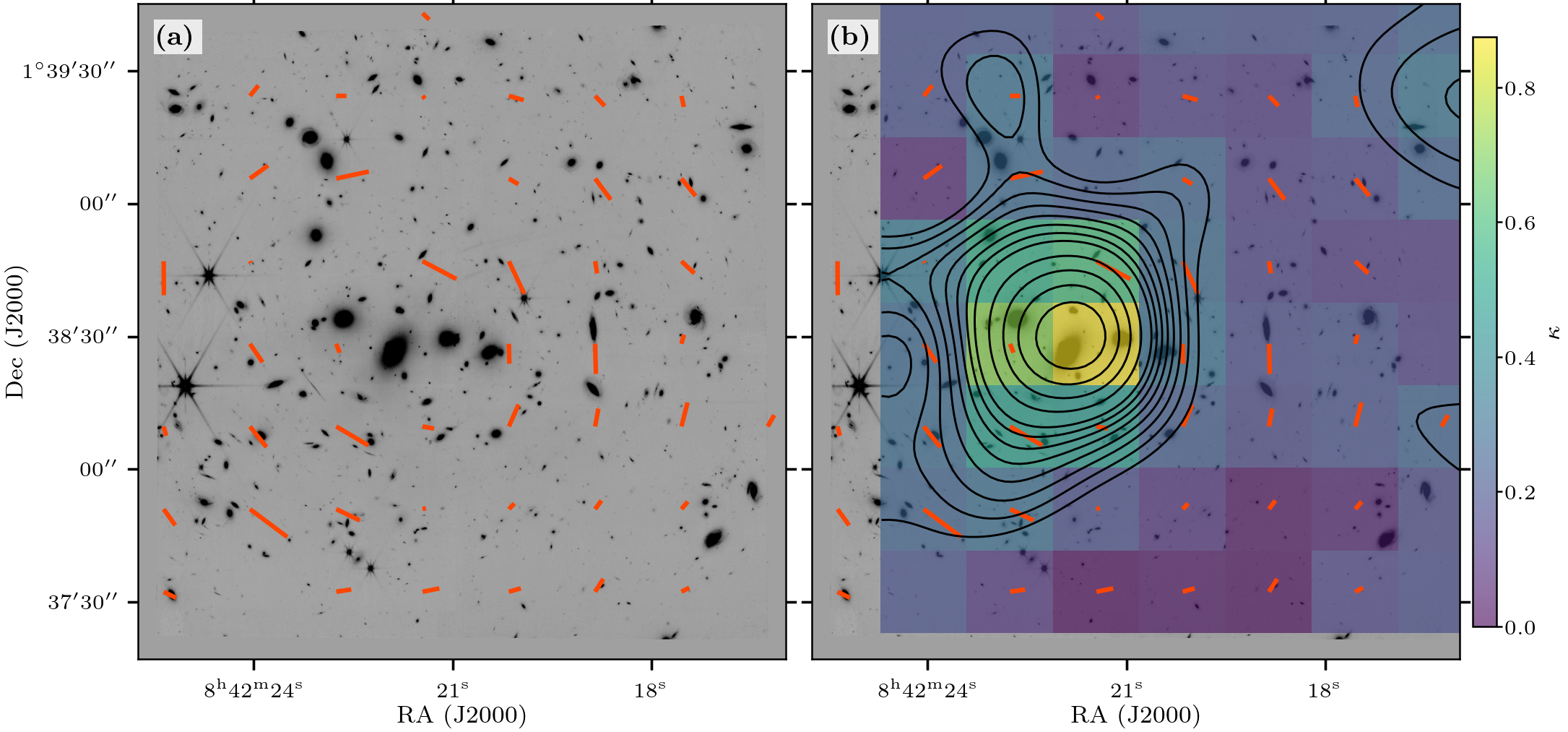}
    \caption{\small The WL reconstruction of CLIO. (a) The average shear field (orange): the length of each line is proportional to the shear's strength $\langle g \rangle_{ij}$ and its angle matches $\langle \phi \rangle_{ij}$ in the corresponding grid cell. (b) The convergence map with its contours (black) and the shear lines overplotted. The minimum of $\kappa$ is set to zero and the contour levels are as in Figure~\ref{fig:A2744 kappa}. A cell with $\kappa=1$ contains $2.3\times10^{13}\,M_\odot$ ($\Sigma_c\mathcal{J}$). The upper NIRCam module, which contains the cluster, is shown; the reconstruction uses both modules.}
    \label{fig:CLIO maps}
\end{figure*}

The reconstructed shear field of CLIO is shown in Figure~\ref{fig:CLIO maps}a. A coherent tangential alignment pattern is detected around the cluster centre, demonstrating the presence of a measurable WL signal.
The field consists of two NIRCam modules. The reconstruction uses both of them, while the figures show the upper module, which contains the cluster; no significant structure is found in the lower module.

The corresponding convergence map is presented in Figure~\ref{fig:CLIO maps}b. The reconstruction reveals a dominant mass concentration centered near the BCG, which coincides with the principal light concentration of the cluster. 
As with the other systems analysed in this work, the recovered mass distribution was obtained solely from the WL signal, without incorporating any information regarding cluster-member galaxies or their luminosities.

\begin{figure*}
    \centering
    \includegraphics[height=1.5in]{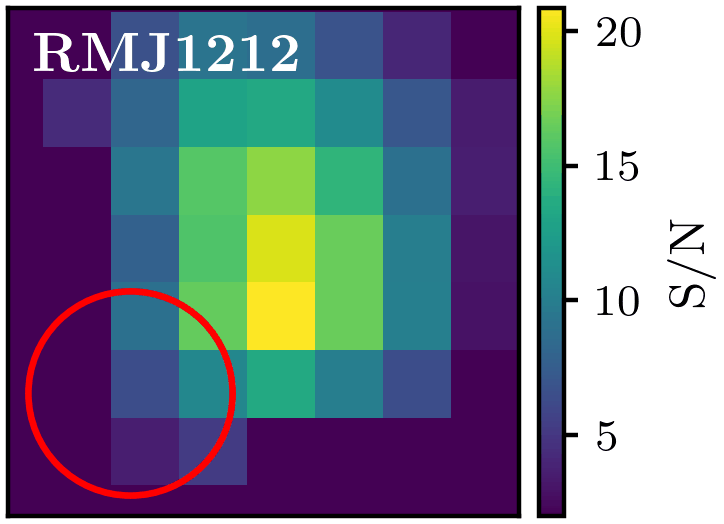}
    \hfill
    \includegraphics[height=1.5in]{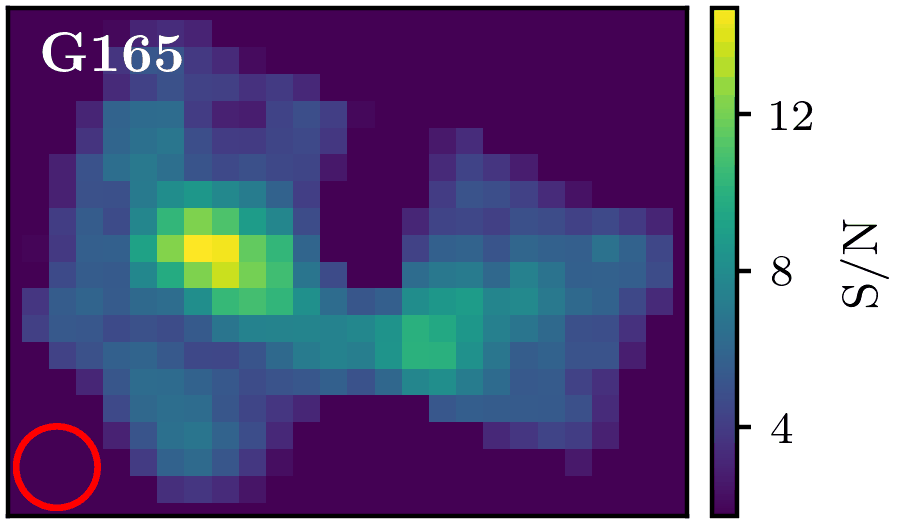}
    \hfill
    \includegraphics[height=1.5in]{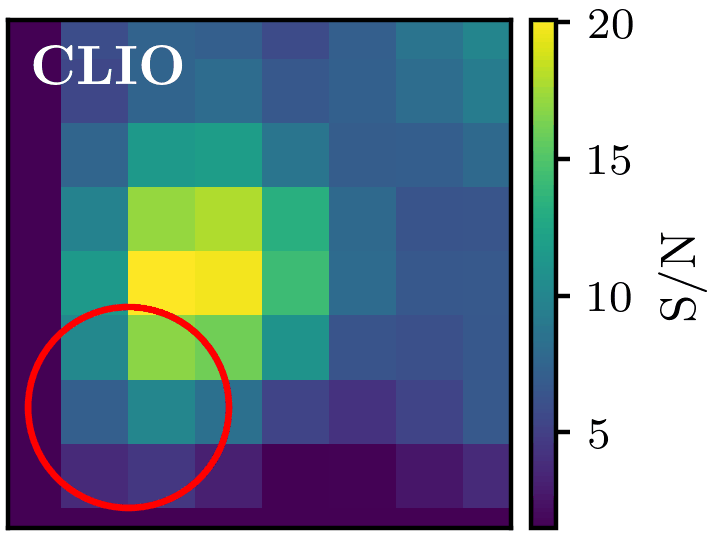}
    \\[0.6em]
    \includegraphics[height=1.5in]{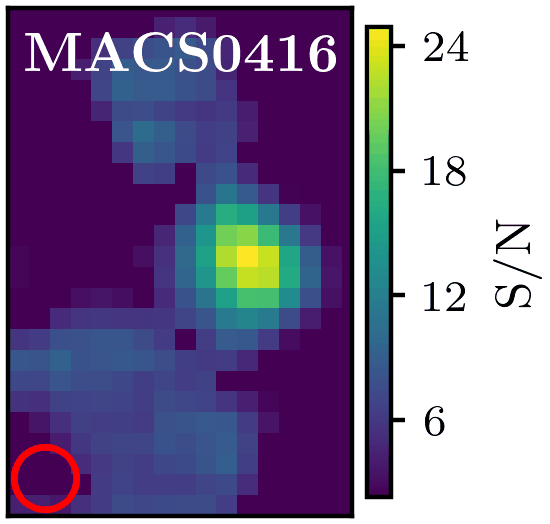}
    \hfill
    \includegraphics[height=1.5in]{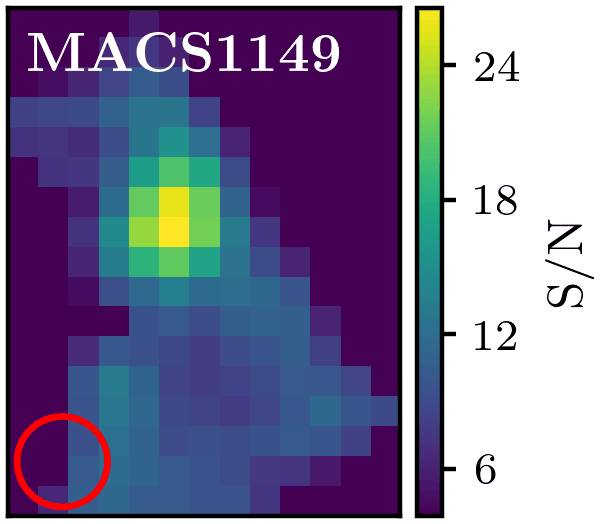}
    \hfill
    \includegraphics[height=1.5in]{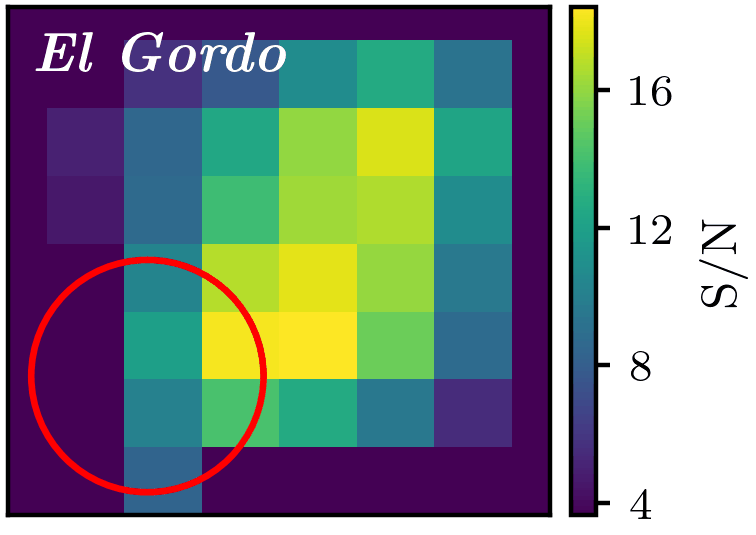}
    \caption{\small Signal-to-noise maps of RMJ1212, G165 and CLIO (top) and of MACS0416, MACS1149 and \emph{El Gordo} (bottom), each on the grid adopted for the cluster: the convergence averaged within a circle of radius 1.5 cell sides ($34''$, $21''$, $29''$, $30''$, $37''$ and $36''$; red circle), divided by the bootstrap noise of this average. For RMJ1212 and CLIO, the NIRCam module containing the cluster is shown.}
    \label{fig:signal to noise}
\end{figure*}

The relatively small number of available background sources results in a noisier reconstruction than that obtained, for example, for A2744. We adopt an $8\times18$ grid, with cells of $19.5''\times18.7''$ ($108\times103$\,kpc) and on average 15 galaxies per cell; with finer grids the cells of the cluster core contain fewer than eight galaxies, and the core is not seen in the reconstruction.
Nevertheless, the principal mass concentration remains clearly identifiable in the signal-to-noise map (aperture radius $29''$, Figure~\ref{fig:signal to noise}), with an aperture signal-to-noise ratio of 12.8. The median bootstrap uncertainty of a cell is $\sigma_\kappa = 0.061$, and the scatter of the B-mode map is 0.070 (Section~\ref{sec:Error estimation}). 

Applying the mass-estimation procedure described in Section~\ref{sec:Mass estimation}, the 9 selected cells, around the BCG, contain $M = (1.07 \pm 0.12)\times10^{14}\ M_\odot$ with the minimum of the convergence set to zero, and $(0.61 \pm 0.09)\times10^{14}\ M_\odot$ with the outer field set to zero. Within 250\,kpc of the BCG we obtain $M(<250\,{\rm kpc}) = (1.51 \pm 0.18)\times10^{14}\ M_\odot$ and $(0.63 \pm 0.11)\times10^{14}\ M_\odot$, respectively. The preliminary strong-lensing models of \citet{Griffiths_2018}, built without confirmed multiple images and scaled to the radius of the observed arcs, enclose $\sim4\times10^{13}\,M_\odot$ within $15''$ (about 80\,kpc). Our mass within 250\,kpc is larger, as expected, but their radius of $15''$ is smaller than one of our cells ($19''$), so a more detailed comparison is not possible. \citet{Griffiths_2018} noted that WL measurements are needed to constrain the mass distribution beyond the core; to our knowledge, the present reconstruction is the first WL measurement of CLIO.

% \FloatBarrier

% \FloatBarrier

\section{Discussion}
\label{sec:Discussion}

\subsection{Performance of the JEWELS pipeline}

The primary objective of this work was to develop a WL pipeline capable of simply and quickly reconstructing the projected mass distribution of galaxy clusters from JWST imaging data. The results presented in Section~\ref{sec:Results} demonstrate that the pipeline recovers coherent tangential shear patterns and produces physically plausible convergence maps for all seven clusters analysed in this work.

The end-to-end test with simulated galaxies lensed by a known mass distribution (Section~\ref{sec:end-to-end}) provides a direct check of the whole pipeline, from the shape measurement to the convergence map. For galaxies covering the whole field, the pipeline recovers the amplitude of the input convergence: a straight line fitted to the recovered against the true convergence of all cells has a slope of 1.01. The correlation coefficient between the recovered and true convergence of the cells is 0.78, and their rms difference is 0.07. Even with a perfect shape measurement the correlation improves only to 0.82. The remaining differences come from the shape noise of the background galaxies, which can be reduced only by a higher source density, and from the inversion itself, since even the exact reduced shear of the model gives a correlation of 0.92 (Section~\ref{sec:end-to-end}). The same simulations show that the bootstrap underestimates the true uncertainty by about 12 per cent, which we corrected for with a factor of 1.15 (Section~\ref{sec:Error estimation}).

The comparison of the masses with previous works is limited by the different radii and centres used, and is detailed for each cluster in Section~\ref{sec:Results}. Where the comparison can be made at the same radius and centre, WL masses lie close to, or slightly below, our lower value (outer field set to zero), whereas the masses of strong-lensing and combined strong-lensing and WL models are close to or above our upper value (minimum set to zero) in all clusters: by up to $\sim$40 per cent for A2744, MACS1149 and \emph{El Gordo}, and by a factor of about two within 250\,kpc for MACS0416. For A2744, the strong-lensing model of UNCOVER covers most of our field, which allows a comparison of the maps themselves: within its field, the model agrees with our convergence with the minimum set to zero, at all radii between 250 and 1000\,kpc of the BCG, whereas with the outer field set to zero our convergence is lower by about 0.2 at all radii (Appendix~\ref{app:SL comparison}). For RMJ1212, our mass within 250\,kpc is already slightly below the strong-lensing mass within the smaller Einstein radius. The upper value is therefore itself an underestimate when the minimum of the convergence still lies within the cluster, as in the small fields of MACS1149 and \emph{El Gordo}. Nevertheless, the main mass structures are recovered in all seven clusters: the dominant concentrations are detected with aperture signal-to-noise ratios of 7--32, and the maps reproduce the morphologies known from previous lensing analyses, such as the substructures of A2744, the elongated core of MACS0416 and the two subclusters of \emph{El Gordo}, although they rely solely on the WL signal of the background galaxies, without information on cluster-member galaxies or previously derived mass models. The masses within 250 and 500\,kpc of the cores, however, should be regarded as lower limits in fields that are largely filled by the cluster.

The performance of the pipeline depends strongly on the density of background sources. The resolution study of A2744 (Section~\ref{sec:Source density and structure detection}) shows that its northern substructure is detected at all three resolutions, but that finer grids come at the cost of noisier cells and of more cells with too few galaxies. In the lower-density fields of the other clusters, the achievable resolution is therefore lower, but the dominant mass concentrations remain clearly detected.

The main limitations of the method are related to the small field of view. First, the zero point of the convergence cannot be determined from the shear, and in fields of 1--2\,Mpc, which are largely filled by the cluster, no part of the field is free of cluster mass. The resulting uncertainty of the masses (a factor of $\sim$1.5--2.5 at 250\,kpc and larger at larger radii) exceeds the statistical uncertainty, and we therefore give both choices. In principle, strong-lensing constraints can help break this degeneracy, whether by a joint strong- and weak-lensing analysis \citep[e.g.][]{Bradac2005, Cha_2024}, or simply as an anchor of the normalisation of the convergence. Here, we do not make use of any such information, but for A2744 we show in Appendix~\ref{app:SL comparison} the comparison with a strong-lensing model.

Second, the inversion assumes zero shear outside the field and in cells with too few galaxies, which reduces the recovered amplitude near the field edges and in the cluster cores, where background galaxies are scarce. Third, the use of a single PSF for all mosaics introduces a small additive shear, whose effect on the convergence (less than 0.01 per cell) is well below the statistical uncertainty (Section~\ref{sec:psf test}). Larger fields, such as mosaics of several JWST pointings or wide-field data, would reduce the first two limitations.

\subsection{The PSF of the PEARLS mosaics}
\label{sec:psf test}

As described in Section~\ref{sec:data}, all clusters are analysed with the UNCOVER F200W PSF. To test this choice, we built a PSF for several of the PEARLS mosaics by stacking its stars (8--21 per mosaic) and refitted 800 galaxies per cluster with it. The PSF built for each PEARLS mosaic has the same width as the UNCOVER F200W PSF, but its small elongation points in a different direction, since the observations were taken at different telescope orientations. Using the UNCOVER PSF instead of the mosaic's own PSF shifts all galaxy ellipticities by about 0.02--0.03. This changes $\kappa$ by less than 0.01 per cell, well below its uncertainty (0.045--0.063), so we can safely use the UNCOVER PSF for all clusters.

\subsection{Mass and light distributions}

In all seven clusters, the reconstructed convergence maps broadly follow the observed light distributions (Figures~\ref{fig:A2744 kappa}, \ref{fig:MACS0416 maps}b, \ref{fig:MACS1149 maps}b, \ref{fig:ElGordo maps}b, \ref{fig:rmj1212 maps}b, \ref{fig:G165 maps}b and \ref{fig:CLIO maps}b). The main mass concentrations coincide with the principal concentrations of cluster galaxies: the core and the northern and north-western structures of A2744, the two BCGs of MACS0416, the BCG of MACS1149, the two subclusters of \emph{El Gordo}, the chain of bright galaxies of RMJ1212, the two central concentrations of G165, and the BCG of CLIO (Section~\ref{sec:Results}).
This agreement is notable because the reconstruction uses only the ellipticities of the background galaxies, with no input on the positions or luminosities of the cluster galaxies.

At the resolution of our grids (cells of 14--25$''$, i.e., $\sim$70--185\,kpc), the position of a mass peak is known only as the cell in which it lies, and noise can shift it to a neighbouring cell. A more detailed comparison, for example of the mass-to-light ratio across the cluster, would require finer grids and therefore higher source densities. Some differences between the mass and light distributions are in any case expected, since WL measures the total projected mass, which is dominated by dark matter, whereas the light traces only the stars of the cluster galaxies.

\section{Conclusions} \label{sec:Summary and conclusions}

In this work we constructed JEWELS, a pipeline that measures the shapes of background galaxies in JWST images, uses them to detect the WL signal of a galaxy cluster, and recovers the cluster's projected mass map. The input for the pipeline is the cluster's image and PSF, and a corresponding catalogue and segmentation map. From the catalogue we use only the positions, sizes, orientations, fluxes and photometric redshifts of the sources; all but the redshifts can be measured from the image itself, while the photometric redshifts require imaging in several bands. The shapes are measured by fitting each galaxy with a S\'ersic profile convolved with the PSF, which is the only assumption on the light profiles, and are calibrated with simulated galaxies. The shear field is reconstructed on a grid of cells with inverse-variance weights, and the convergence is obtained by a Kaiser--Squires inversion. Its uncertainty is estimated via a bootstrap of the source galaxies, calibrated on simulations, and using the B-mode map.

We validated the pipeline with simulated galaxies lensed by a known mass distribution and processed in the same way as the real data. For galaxies covering the whole field, the pipeline recovers the amplitude of the input convergence: a straight line fitted to the recovered against the true convergence of the cells has a slope of 1.01. The rms difference is 0.07 per cell, and it is caused mainly by the shape noise of the galaxies and by the inversion itself, rather than by the shape measurement.

The process of the work emphasised the difficulties in this type of research. We are always constrained by the number density of sources detected in the examined field, and we need to balance the choice of a resolution that provides more detail with the necessity of less noisy averages to significantly detect structures. For A2744, the northern substructure is detected at all three resolutions tested, but the finer grids come at the cost of noisier cells and of more cells with too few galaxies. In addition, we found that a minimum of eight galaxies per cell is required for a reliable reconstruction.

We applied the pipeline to seven galaxy clusters: A2744, MACS0416, MACS1149, \emph{El Gordo}, RMJ1212, G165 and CLIO. In all seven, the main mass concentration is detected at high significance (aperture signal-to-noise ratios of 7--32, the lowest for \emph{El Gordo}, with only 714 background galaxies at $z=0.87$), and the convergence maps broadly follow the light distributions, even though no information on the cluster galaxies was used. The masses depend on the zero point of the convergence, which cannot be determined from the shear in fields that are largely filled by the cluster, and we therefore give them for two choices: the minimum of the map set to zero, and the median of the outer field (beyond 800\,kpc from the BCG) set to zero. For A2744, where the comparison can be made at the same radius, the published values lie between, or slightly below, these two choices. The comparison with strong-lensing models, whose masses are close to or above our upper value in all clusters, suggests that, on our grids, the mass of the cluster cores is underestimated.

We hope that our results will open the door to using this pipeline for future analysis and study of more galaxy clusters, in particular with larger JWST mosaics, deeper images, or larger samples, which would reduce the main limitations of the method, the small field of view and the resulting uncertainty of the zero point. While JEWELS was developed primarily for JWST, it can in principle also be applied to other space-based imaging, for example from \textit{Euclid} or the recently launched \textit{Nancy Grace Roman Space Telescope}.

\FloatBarrier

\section*{Data availability} \label{sec:Data availability}

% \textcolour{red}{Needed for RMJ1212, CLIO and G165.}

% The image of RMJ1212 can be found in the DJA website \hyperlink{https://dawn-cph.github.io/dja/imaging/v7/?search=1212}{here}. 

The image, catalogue and segmentation map of A2744, as well as the PSFs we used in this work, can all be found in the UNCOVER programme website \href{https://jwst-uncover.github.io/DR2.html}{here}. 

The WL pipeline is available at a GitHub repository \href{https://github.com/golubmir/JEWELS}{here}. 

\section*{Acknowledgements} \label{sec:Acknowledgments}
We thank S.~P.~Willner for useful comments on the manuscript, and A.~K.~Meena for fruitful discussions on the pipeline. 
This work is supported by  Israel Science Foundation Grant No. 864/23. MG is grateful for the support from the Clore Israel Foundation through the Clore Scholars Programme. RAW acknowledges support from NASA JWST Interdisciplinary Scientist grants
NAG5-12460, NNX14AN10G and 80NSSC18K0200 from GSFC. LJF acknowledges support from the University of Texas at Austin Cosmic Frontier Center.
This work is based on observations made with the NASA/ESA/CSA \textit{James Webb Space Telescope}. The data were obtained from the Mikulski Archive for Space Telescopes at the Space Telescope Science Institute, which is operated by the Association of Universities for Research in Astronomy, Inc., under NASA contract NAS 5-03127 for JWST. These observations are associated with JWST programmes GTO-1176 (PEARLS) and GO-2561 (UNCOVER), ERS-1324 and DD-2756.
% Some of The data products presented herein were retrieved from the Dawn JWST Archive (DJA). DJA is an initiative of the Cosmic Dawn centre (DAWN), which is funded by the Danish National Research Foundation under grant DNRF140.

\bibliographystyle{mnras}
\bibliography{bibliography}

\newpage

% \FloatBarrier

% \FloatBarrier
% \FloatBarrier

% \FloatBarrier

\clearpage
\FloatBarrier

% \FloatBarrier
% \FloatBarrier

% \FloatBarrier
% \FloatBarrier

% \FloatBarrier
\FloatBarrier

% \FloatBarrier
% \FloatBarrier

% \FloatBarrier
% \FloatBarrier

% \FloatBarrier

\appendix

\section{Comparison with the strong-lensing model of A2744}
\label{app:SL comparison}

\begin{figure*}
    \includegraphics[width=\textwidth]{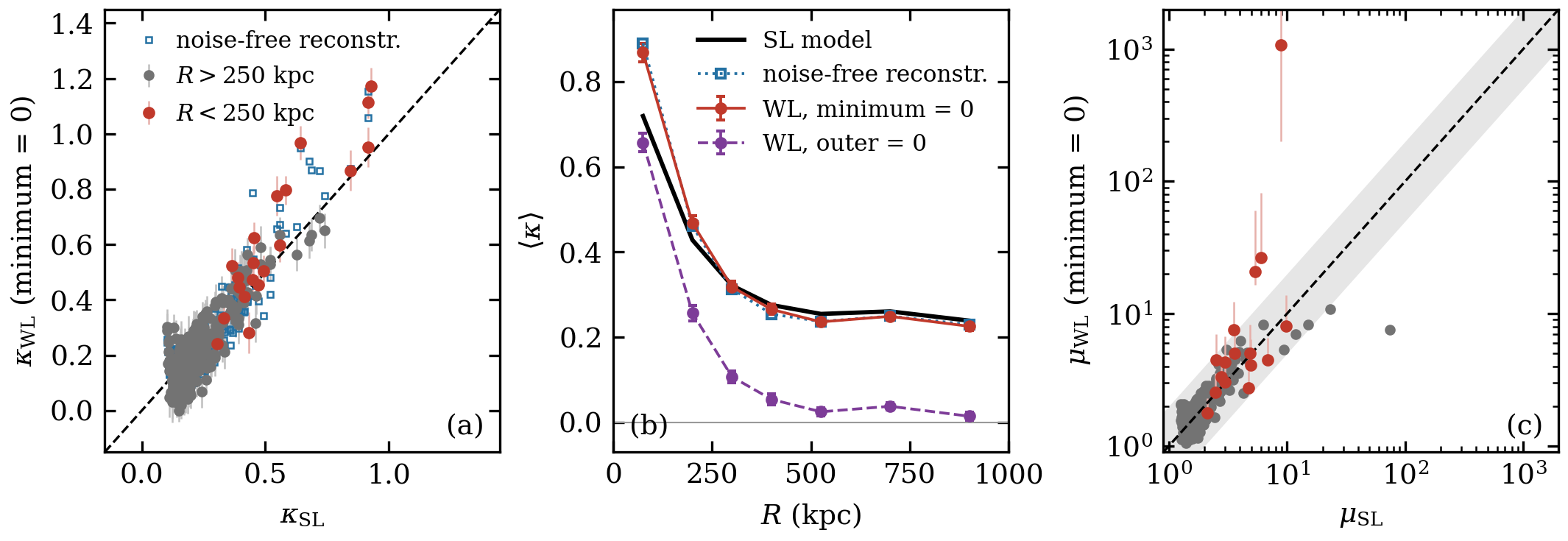}
    \caption{\small Comparison of our reconstruction of A2744 with the UNCOVER strong-lensing model (version 2.0), scaled to $z = 2.08$, in the cells of the $37\times32$ grid. (a) Our convergence (minimum set to zero) against that of the model, for cells within (red) and beyond (grey) 250\,kpc from the BCG, with their bootstrap uncertainties. Blue squares show the noise-free reconstruction: the reduced shear of the model at the positions and redshifts of our galaxies, reconstructed as the data. (b) Mean convergence in annuli around the BCG, for the model (black), our map with the minimum (red) or the outer field (purple) set to zero, and the noise-free reconstruction (blue). (c) Magnification of our map against that of the model; error bars show the 16th--84th percentiles of the bootstrap realisations for the inner cells. The dashed lines mark equality, and the grey band a factor of two.}
    \label{fig:SL comparison}
\end{figure*}

We compared our reconstruction of A2744 with the UNCOVER strong-lensing model of \citet{Furtak_Zitrin_2023}, in its updated version 2.0 \citep{Price2025}, whose convergence and shear maps are public. The maps are normalised to $D_{ls}/D_s = 1$; we scaled them to the median redshift of our background galaxies, $z = 2.08$ ($D_{ls}/D_s = 0.77$), as for the masses (Section~\ref{sec:Mass estimation}). We averaged $\kappa$, $\gamma_1$ and $\gamma_2$ of the model in each cell of our $37\times32$ grid, and used the 259 cells that the model covers to at least 95 per cent. The magnification of each cell, $\mu = 1/[(1-\kappa)^2 - |\gamma|^2]$, was computed from these averages. For our map we use $\mu = 1/[(1-\kappa)^2(1-|g|^2)]$, with the measured reduced shear $g$ of the cell, and its uncertainty from the 100 bootstrap realisations (Section~\ref{sec:Error estimation}). The comparison is shown in Figure~\ref{fig:SL comparison}.

\textit{Convergence.} The two maps agree cell by cell with a correlation of 0.91 (Figure~\ref{fig:SL comparison}a). With the minimum of our map set to zero, the mean difference within the model's field is $0.00$, and the radial profiles agree from 250 to 1000\,kpc (Figure~\ref{fig:SL comparison}b). With the outer field set to zero, our map is lower by $0.21$ on average, almost uniformly with radius, i.e., by a mass sheet. Within the model's field, the strong-lensing model therefore favours the first of our two zero points. Note, however, that the model is constrained by multiple images, which lie around the core and the northern and north-western substructures, so its level between and beyond them is constrained less directly. Within 150\,kpc of the BCG our map is higher than the model (0.87 against 0.72), and the slope of our convergence against that of the model is 1.15.

To separate the effect of the method, we assigned to each of our galaxies the reduced shear of the model at its position and redshift, without shape noise, and reconstructed it with the same weights, grid and inversion. Galaxies with $\kappa \geq 1$ or $|g| \geq 1$ in the model (226 of the 11,794 within its field) were excluded. This noise-free reconstruction follows the structure of the model (correlation 0.92) but has a slope of 1.19 against it, and the excess is concentrated in the core: within 150\,kpc it gives 0.89, close to the 0.87 of our map (Figure~\ref{fig:SL comparison}b). The excess arises because the galaxies measure the reduced shear, which exceeds the shear where $\kappa$ is large, whereas the inversion treats it as the shear: with the shear instead of the reduced shear, the slope is 0.84, as in the end-to-end test (0.86; Section~\ref{sec:end-to-end}). The effect is larger than in that test (slope 1.06 with the reduced shear), since the UNCOVER model is more concentrated than our toy model: 5 per cent of the galaxies within its field lie where $\kappa > 0.5$, compared with 1 per cent for the toy model. Against the noise-free reconstruction, our map has a slope of 0.88 and a correlation of 0.91. The higher convergence of our map in the core is therefore caused by the reconstruction method, not by a difference between the data and the model.

\textit{Magnification.} Outside 250\,kpc from the BCG, the magnification of our map (minimum set to zero) agrees with that of the model, with a median ratio of 0.99 and a scatter of 0.11\,dex; all but two of the 239 cells agree within a factor of two, although the magnification of the model reaches 74 in some of them (Figure~\ref{fig:SL comparison}c). Within 250\,kpc, the median ratio is 1.11, but the scatter is 0.54\,dex, and the bootstrap uncertainty of a single cell reaches a factor of 36. Near the critical curves, $(1-\kappa)^2$ and $|\gamma|^2$ nearly cancel, so the magnification there cannot be constrained by WL. In 4 of these cells the magnification of the model is not defined, because $(1-\kappa)^2 < |\gamma|^2$ for the cell averages. With the outer field set to zero, our magnification is lower than that of the model, with a median ratio of 0.61.

\bsp	% typesetting comment
\label{lastpage}

\end{document}